\documentclass[a4paper,11pt]{article}
\pdfoutput=1

\usepackage{jheppub}

\usepackage[T1]{fontenc}
\usepackage{multirow,bbold,slashed}
\usepackage{booktabs}

\allowdisplaybreaks

\definecolor{nicered}{rgb}{0.7,0.1,0.1}
\definecolor{nicegreen}{rgb}{0.1,0.5,0.1}
\definecolor{niceblue}{rgb}{0.0,0.1,0.7}
\hypersetup{colorlinks,citecolor=niceblue,linkcolor=niceblue,urlcolor=niceblue}

\usepackage[normalem]{ulem}

\def \bm#1{\mbox{\boldmath$#1$\unboldmath}}
\def \beq{\begin{equation}}
\def \eeq{\end{equation}}
\def \bea{\begin{eqnarray}}
\def \eea{\end{eqnarray}}

\title{How broad is the top?}

\author[a]{Ulrich Haisch}

\affiliation[a]{Max Planck Institute for Physics, \\ Boltzmannstr.~8, 85748 Garching, Germany}

\emailAdd{haisch@mpp.mpg.de}

\preprint{MPP-2026-231}

\abstract{The top-quark width is measured to a precision of only about~10\% to 15\%. How~much room does this leave for new physics? We address this question in the Standard Model~(SM) effective field theory, combining top-quark decay and production with electroweak~(EW) precision observables and flavour physics. The strongest constraints come not from top-quark measurements but from loop effects enhanced by the top-quark Yukawa coupling, which feed into the Peskin-Takeuchi~$T$ parameter and flavour-changing $Z$-boson couplings through renormalisation-group evolution. The top-quark width can then deviate from its SM value by at most about~6\% with sizeable EW~dipole operators and by roughly~2\% without them. In composite Higgs models with loop-suppressed dipoles, the shift is typically~1\% and stays within about~3\%. Since dipoles are loop suppressed in weakly coupled extensions of the SM as well, we expect effects beyond a few percent to be generically hard to obtain with heavy new particles. A threshold scan at the electron-positron stage of the Future Circular Collider could test the largest of these deviations, which are out of reach at the Large Hadron Collider, while 1\% effects would also require theoretical~advances.}

\begin{document}
\maketitle
\flushbottom

\section{Introduction}
\label{sec:introduction}

If you open the latest Particle Data Group~review~\cite{ParticleDataGroup:2026aaa}, you find that the widths of the four heaviest Standard Model~(SM) particles are known with strikingly different precision:\footnote{The quoted Higgs width assumes that the effective couplings in on- and off-shell $h \to ZZ^\ast \to 4\ell$ production are the same. Without such an assumption, the LHC measures only ratios of Higgs couplings.}
\beq
\begin{gathered}
\Gamma_W = 2.14 \left ( 1 \pm 2.3\% \right ) \, {\rm GeV} \,, \qquad
\Gamma_Z = 2.4955 \left ( 1 \pm 0.092 \% \right ) \, {\rm GeV} \,, \\[2mm]
\Gamma_h = 3.0 \left ( 1 ^{+50\%}_{-23\%} \right ) \, {\rm MeV} \,, \qquad
\Gamma_t = 1.42 \left ( 1 ^{+13\%}_{-11\%} \right ) \, {\rm GeV} \,.
\end{gathered}
\label{eq:heavywidths}
\eeq
Much of this is down to how each width is measured. At the Large Electron-Positron collider~(LEP), the $Z$~boson was produced on resonance, and its line shape was mapped by scanning the beam energy~\cite{ALEPH:2005ab}. The $W$ boson, produced in pairs, offers no such scan, so its width has to be read off the tails of mass distributions~\cite{ALEPH:2013dgf,CDF:2007ugt,D0:2009vpf,ATLAS:2024erm}. The~Higgs width is far below any detector resolution and is accessible only indirectly~\cite{Kauer:2012hd,Caola:2013yja,CMS:2022ekd,ATLAS:2023dnm}. The~top quark is the odd one~out. It was discovered at the Fermilab Tevatron~\cite{CDF:1995wbb,D0:1995jca}, is produced in huge numbers at the Large Hadron Collider (LHC)~\cite{ATLAS:2022aof}, and its width is not small. Yet jet energy resolution blurs the reconstructed mass peak by about ten times $\Gamma_t$~\cite{CDF:2013fsj,ATLAS:2017vgz,CMS:2016dqs}. Indirect determinations, meanwhile, have to assume something about the very $Wtb$ vertex they probe~\cite{D0:2012ejw,CMS:2014mxl,Baskakov:2018huw,Herwig:2019obz}.

So how much can physics beyond the SM~(BSM) change the top-quark decay width? A recent study asked whether the top quark could have a second, experimentally accessible decay mode into a charm quark and a new light spin-zero particle~\cite{Dobrescu:2026ivw}. Here we take a complementary approach and consider heavy BSM physics described by the SM effective field theory~(SMEFT)~\cite{Buchmuller:1985jz,Grzadkowski:2010es,Brivio:2017vri,Isidori:2023pyp}, which provides a systematic and model-independent framework for assessing how much the top-quark decay width can change.

Focusing on the dominant tree-level contributions to the $t \to bW$ decay, we find that, once the existing constraints from top-quark physics, electroweak precision observables~(EWPOs) and flavour physics are taken into account and barring tuned cancellations with operators not considered here, the top-quark width can deviate from~its~SM prediction by at most about 6\%. Effects of this size require sizeable contributions from electroweak~(EW) dipole operators. If only current operators have large Wilson~coefficients, the deviations are limited to roughly~2\%. That loop effects enhanced by the top-quark Yukawa coupling turn EWPOs and rare decays into sensitive probes of anomalous top-quark couplings is well known, and global SMEFT analyses have used this to constrain the corresponding Wilson coefficients~\cite{Brod:2014hsa,deBlas:1507.00757,Bissmann:1909.13632,Bissmann:2020mfi,Bruggisser:2021duo,Bruggisser:2022rhb,Garosi:2310.00047,Allwicher:2023shc,Bartocci:2023nvp,deBlas:2025xhe}. Our focus is different. Rather than bounding the Wilson coefficients themselves, we ask how much room the existing constraints leave for the top-quark width. We provide pocket formulae that make the origin of each constraint transparent, include the $b \to s$ dipole contributions to the inclusive $B \to X_s \gamma$ decay induced by renormalisation-group~(RG) evolution, and confront the model-independent maximal deviations with explicit BSM~models.

We then turn to composite Higgs~(CH) models~\cite{Agashe:2004rs,Agashe:2005dk,Contino:2006nn,Panico:2015jxa}, in which the top quark acquires its mass through partial compositeness~\cite{Kaplan:1991dc} and the size of the Wilson coefficients is set by the strongly-interacting light Higgs~(SILH) power counting~\cite{Giudice:2007fh}, and ask whether they can saturate the maximal deviations allowed by the model-independent analysis. If the elementary gauge bosons couple minimally to the strong sector, the EW~dipole operators arise only at the loop~level, and the top-quark width deviates from its SM value by at most about 3\%, and typically by about 1\%. Deviations of up to roughly 4\% are possible only if the dipole operators are not loop suppressed and the composite resonances are as light as~$2 \, {\rm TeV}$. Since EW~dipole operators are generically loop suppressed in weakly coupled renormalisable extensions of the SM~\cite{Arzt:1994gp,Einhorn:2013kja}, we expect most models with heavy new particles to change the top-quark width by no more than a few percent, comparable to the effect of a new light decay channel~\cite{Dobrescu:2026ivw}.

The remainder of the paper is organised as follows. In~Section~\ref{sec:anatomy} we discuss the SMEFT~anatomy of the top-quark decay observables, the $Z b \bar b$ couplings and $B \to X_s \gamma$, and illustrate how RG effects induce contributions to EWPOs and flavour-changing neutral currents~(FCNCs). Section~\ref{sec:modelindependent} contains our model-independent analysis, including pocket formulae for all observables and the results of a global fit. In~Section~\ref{sec:modeldependent} we study~CH~models and determine the maximal deviations in the top-quark observables that are compatible with the existing~constraints. We conclude and provide an outlook in~Section~\ref{sec:conclusions}. Appendix~\ref{app:toponly} shows, for comparison, the constraints obtained from top-quark observables alone.

\section{SMEFT anatomy}
\label{sec:anatomy}

This section collects how the observables most sensitive to anomalous interactions of the third-generation quarks depend on the relevant dimension-six Wilson coefficients. We work in the Warsaw basis~\cite{Grzadkowski:2010es} and write the effective Lagrangian as
\beq
\mathcal{L}_{\rm SMEFT} = \mathcal{L}_{\rm SM} + \sum_i \frac{C_i}{\Lambda^2} \, Q_i \,,
\label{eq:LSMEFT}
\eeq
where $\mathcal{L}_{\rm SM}$ denotes the SM Lagrangian, $Q_i$ are the dimension-six operators, $C_i$ are the corresponding dimensionless Wilson coefficients and $\Lambda$ is the scale of new physics. Here we keep only terms linear in the Wilson coefficients, i.e.~the interference of dimension-six and SM amplitudes. All Wilson coefficients are taken to be real throughout.

\subsection{Top-quark decay}
\label{sec:topdecay}

At tree~level the $t \to bW$ decay width is modified as follows~\cite{Boughezal:2019xpp}
\beq
\frac{\Delta\Gamma_t}{\Gamma_t} \simeq \epsilon \left[ 2 \hspace{0.25mm} C_{Hq}^{(3)} - 2.75 \hspace{0.25mm} C_{tW} + \frac{m_b}{m_t} \Big( 4.3 \hspace{0.25mm} C_{bW} - 1.2 \hspace{0.25mm} C_{Htb} \Big) \right] ,
\label{eq:DGammat}
\eeq
where $\epsilon = v^2/\Lambda^2$ and $v \simeq 246\,{\rm GeV}$ is the Higgs vacuum expectation value. The same operators also modify the fractions $F_i = \Gamma_i/\Gamma_t$ of top-quark decays into longitudinal~($i=0$), left-handed~($i=L$) and right-handed~($i=R$) $W$ bosons. We find\footnote{The $C_{Htb}$ term in the leading order result for the longitudinal fraction given in (13) of~\cite{Boughezal:2019xpp} contains a factor $1 + m_W^2/m_t^2$ that should be absent. Without it, the expression agrees with our explicit calculation and is consistent with the total width given in the same reference.}
\begin{align}
\Delta F_0 & \simeq \epsilon \left[ 1.0 \hspace{0.25mm} C_{tW} - \frac{m_b}{m_t} \Big( 1.6 \hspace{0.25mm} C_{bW} - 0.42 \hspace{0.25mm} C_{Htb} \Big) \right] , \label{eq:DF0} \\[2mm]
\Delta F_L & \simeq \epsilon \left[ -1.0 \hspace{0.25mm} C_{tW} - \frac{m_b}{m_t} \Big( 0.78 \hspace{0.25mm} C_{bW} + 0.04 \hspace{0.25mm} C_{Htb} \Big) \right] , \label{eq:DFL} \\[2mm]
\Delta F_R & \simeq \epsilon \; \frac{m_b}{m_t} \, \Big( 2.3 \hspace{0.25mm} C_{bW} - 0.39 \hspace{0.25mm} C_{Htb} \Big) , \label{eq:DFR}
\end{align}
which satisfy $\Delta F_0 + \Delta F_L + \Delta F_R = 0$ up to rounding. The~numerical coefficients in~\eqref{eq:DGammat} and \eqref{eq:DF0}--\eqref{eq:DFR} correspond to the pole masses $m_t \simeq 173\,{\rm GeV}$, $m_W \simeq 80.4\,{\rm GeV}$ and $m_b \simeq 4.8\,{\rm GeV}$, and the signs of the dipole contributions refer to the convention for the covariant derivative given below. For the opposite sign convention, the $C_{tW}$ and $C_{bW}$ terms change sign, while the $C_{Hq}^{(3)}$ and $C_{Htb}$ terms do not. The operator $Q_{Hq}^{(3)}$ only rescales the $Wtb$ vertex, $V_{tb} \to V_{tb} \big(1 + \epsilon\,C_{Hq}^{(3)}\big)$. It therefore enters~\eqref{eq:DGammat} through the overall Cabibbo-Kobayashi-Maskawa~(CKM) factor $|V_{tb}|^2$ and drops out of the helicity fractions. Of the operators considered here, the helicity fractions are thus sensitive mainly to $C_{tW}$, which changes the relative weight of longitudinal and transverse~$W$~bosons. The contributions from $Q_{bW}$ and~$Q_{Htb}$ involve right-handed~bottom quarks, so their interference with the SM amplitude requires a chirality flip and is suppressed by the ratio of the bottom- and top-quark masses, $m_b/m_t \simeq 0.028$. In the Warsaw~basis the operators in~\eqref{eq:DGammat} and~\eqref{eq:DF0}--\eqref{eq:DFR} take the~form
\beq
\begin{aligned}
Q_{Hq}^{(3)} &= \big(H^\dagger i\overleftrightarrow{D}^{\,I}_\mu H\big) \big(\bar{q}_3\,\tau^I\gamma^\mu q_3\big) , \\[2mm]
Q_{tW} &= \big(\bar{q}_3\,\sigma^{\mu\nu} u_3\big)\,\tau^I\,\widetilde{H}\hspace{0.25mm} W^I_{\mu\nu} , \\[2mm]
Q_{bW} &= \big(\bar{q}_3\,\sigma^{\mu\nu} d_3\big)\,\tau^I\,H\hspace{0.25mm} W^I_{\mu\nu} , \\[2mm]
Q_{Htb} &= i\big(\widetilde{H}^\dagger D_\mu H\big) \big(\bar{u}_3\,\gamma^\mu d_3\big) ,
\end{aligned}
\label{eq:operators}
\eeq
where $q_3 = (t_L,\,V_{3i}\,d_{Li})$ is the third-generation quark doublet in the up-diagonal flavour basis, $u_3$ and $d_3$ are the third-generation up- and down-type right-handed quark singlets,~$\widetilde{H} = i\tau^2 H^\ast$ is the conjugate Higgs doublet and $\tau^I$ with $I = 1,2,3$ are the Pauli~matrices. The~dipole operators involve $\sigma^{\mu\nu} = i/2 \hspace{0.25mm} \left[ \gamma^\mu, \gamma^\nu \right]$, where the brackets denote the commutator. The Higgs current is defined as $H^\dagger i\overleftrightarrow{D}^{\,I}_\mu H = i H^\dagger \tau^I (D_\mu H) - i (D_\mu H)^\dagger \tau^I H$, and $D_\mu = \partial_\mu + ig_L\hspace{0.25mm} \tau^I/2\, W^I_\mu + ig_Y\hspace{0.25mm} Y B_\mu$ is the $SU(2)_L \times U(1)_Y$ covariant derivative, with $g_L$~and~$g_Y$ the corresponding gauge couplings and $Y$ the hypercharge. Finally, $W^I_{\mu\nu} = \partial_\mu W^I_\nu - \partial_\nu W^I_\mu - g_L\,\varepsilon^{IJK} W^J_\mu W^K_\nu$ is the $SU(2)_L$ field-strength tensor, where $W^I_\mu$ is the corresponding gauge field and $\varepsilon^{IJK}$ is the totally antisymmetric Levi-Civita tensor with~$\varepsilon^{123} = +1$.

\subsection[$Zb\bar b$ couplings]{$\bm{Zb\bar b}$ couplings}
\label{sec:zbb}

At tree~level the operator $Q_{Hq}^{(3)}$ and its $SU(2)_L$-singlet partner
\beq
Q_{Hq}^{(1)} = \big(H^\dagger i\overleftrightarrow{D}_\mu H\big)\big(\bar{q}_3\,\gamma^\mu q_3\big)
\eeq
modify the coupling of the $Z$ boson to left-handed bottom quarks~\cite{Brod:2014hsa}. In units of $g_L/c_w$, the shift is
\beq
\delta g_L^b \simeq -\frac{\epsilon}{2}\,\Big( C_{Hq}^{(1)} + C_{Hq}^{(3)} \Big) \,,
\label{eq:dgLb}
\eeq
where $c_w$ ($s_w$) is the cosine (sine) of the weak mixing angle and the SM coupling is given by $g_L^b = -1/2 + s_w^2/3$. The operators considered here do not modify the right-handed coupling~$g_R^b$ at tree~level. The orthogonal combination $C_{Hq}^{(1)} - C_{Hq}^{(3)}$ instead modifies the~$Zt\bar t$~coupling, which~EWPOs do not test at tree~level. Because $q_3$ contains~$V_{3i}\,d_{Li}$, the combination in~\eqref{eq:dgLb} also generates flavour-changing $Z \bar s b$ and $Z \bar s d$ vertices proportional to the CKM factors $V_{ts}^\ast V_{tb}$ and $V_{ts}^\ast V_{td}$, respectively.

The $Zb\bar b$ couplings have been measured very precisely at LEP and the SLAC Large Detector~(SLD)~\cite{ALEPH:2005ab}. In particular, the ratio $R_b$ of the partial $Z$-boson width into bottom quarks to the total hadronic width constrains deviations in $g_L^b$ at the level of~$10^{-3}$. Barring~accidental cancellations, the existing~$Zb\bar b$~data therefore require
\beq
C_{Hq}^{(1)} = -C_{Hq}^{(3)} \,,
\label{eq:Zbbcus}
\eeq
up to corrections that are effectively loop suppressed. This relation arises naturally in models in which the $Zb_L\bar b_L$ coupling is protected by a custodial symmetry~\cite{Agashe:2006at}.

\subsection[$B \to X_s \gamma$ decay]{$\bm{B \to X_s \gamma}$ decay}
\label{sec:bsgamma}

The $Wtb$ interactions in~\eqref{eq:operators} enter the one-loop $W$-boson-top-quark diagrams that generate the electro- and chromomagnetic dipole operators $Q_7$ and $Q_8$ of the weak effective Hamiltonian~\cite{Buchalla:1995vs,Chetyrkin:1996vx}. In addition, the operator
\beq
Q_{tB} = \big(\bar{q}_3\,\sigma^{\mu\nu} u_3\big)\,\widetilde{H}\hspace{0.25mm}B_{\mu\nu} \,,
\label{eq:QtB}
\eeq
with $B_{\mu\nu} = \partial_\mu B_\nu - \partial_\nu B_\mu$ the $U(1)_Y$ field-strength tensor and $B_\mu$ the corresponding gauge field, contributes to $Q_7$ through the anomalous $\gamma t\bar t$ coupling that it induces~\cite{Aebischer:2015fzz}. Assuming~that no other BSM contributions to the Wilson coefficients~$C_7$ and~$C_8$ are present at the EW matching scale~$\mu_t$, we obtain~\cite{Grzadkowski:2008mf,Aebischer:2015fzz}
\beq
\frac{\Delta{\rm BR}(B\to X_s\gamma)}{{\rm BR}(B\to X_s\gamma)} \simeq \epsilon \left[ 2.5 \hspace{0.25mm} C_{Hq}^{(1)} + 0.81 \hspace{0.25mm} C_{tW} + 2.9 \hspace{0.25mm} C_{tB} - \frac{m_t}{m_b} \Big( 6.0 \hspace{0.25mm} C_{bW} - 1.1 \hspace{0.25mm} C_{Htb} \Big) \right] ,
\label{eq:Bsgamma}
\eeq
for a photon-energy cut of $E_\gamma > 1.6\,{\rm GeV}$, where $m_t$ and $m_b$ denote the $\overline{\rm MS}$ top- and bottom-quark masses at the matching scale, $m_t(\mu_t) \simeq 163 \, {\rm GeV}$ and $m_b(\mu_t) \simeq 2.8 \, {\rm GeV}$. In~deriving~\eqref{eq:Bsgamma} we have normalised to the latest SM prediction~\cite{Misiak:2608.29863} and used~\eqref{eq:Zbbcus} to express $C_{Hq}^{(3)}$ through $C_{Hq}^{(1)}$. At~the matching scale, $B \to X_s\gamma$ is more sensitive to~$C_{tB}$ than to~$C_{tW}$. The~dipole coefficients correspond to $\mu_t = 160\,{\rm GeV}$ and depend logarithmically on~$\mu_t$, because at one loop $Q_{tW}$ and $Q_{tB}$ mix into SMEFT dipole operators with $b \to s$ flavour structure, which contribute to~$Q_7$ at tree~level. In the global analysis of~Section~\ref{sec:modelindependent}, we instead assume that these $b \to s$ dipole operators vanish at the scale~$\Lambda$. Their RG-induced contributions then cancel the $\mu_t$ dependence and effectively replace $\ln \left( \mu_t/m_W \right)$ by $\ln \left( \Lambda/m_W \right)$ in the dipole terms of~\eqref{eq:Bsgamma}, which changes them significantly, see~\eqref{eq:LLbsg}.

In the SM the chirality flip required by~$Q_7$ is provided by the mass of the external bottom quark. The operators $Q_{Htb}$ and $Q_{bW}$ instead couple the $W$ boson to right-handed bottom quarks, so that the flip can occur inside the loop. For~$Q_{Htb}$ it is provided by the top-quark mass, and for~$Q_{bW}$ by the chirality-flipping dipole vertex. This~lifts the $m_b$~suppression and enhances these contributions by a factor of order $m_t/m_b \simeq 58$. In~top-quark decays, the same Wilson coefficients are instead suppressed by $m_b/m_t$, see~\eqref{eq:DGammat} and~\eqref{eq:DF0}--\eqref{eq:DFR}. Hence $B \to X_s\gamma$ probes $C_{bW}$ and $C_{Htb}$ far more precisely than top-quark decays do.\footnote{With $q_3$ as in~\eqref{eq:operators}, $Q_{bW}$ also induces the dipole operator $V_{ts}^\ast\, \bar s_L \sigma^{\mu\nu} b_R F_{\mu\nu}$ at tree~level, which shifts ${\rm BR}(B\to X_s\gamma)$ by about $1.8 \cdot 10^4 \, \epsilon \hspace{0.25mm} C_{bW}$ in relative terms~\cite{Aebischer:2015fzz}. Like~\cite{Grzadkowski:2008mf}, our result~\eqref{eq:Bsgamma} instead assumes~$Q_{bW}$ to be built from $q_3^\prime = (V_{ib}^\ast\, u_{Li},\, b_L)$, for which this term is absent. Since $Q_{bW}$ is not included in our global analysis, see Section~\ref{sec:modelindependent}, this choice has no effect on our results.}

\subsection{Loop-induced effects}
\label{sec:RGeffects}

The relation~\eqref{eq:Zbbcus} should be regarded as a boundary condition at the matching scale~$\Lambda$. Its~custodial protection~\cite{Agashe:2006at} is, however, not stable under quantum corrections. Accidental~symmetries of individual sectors of the SM, such as the custodial $SU(2)$ symmetry of the Higgs sector~\cite{Sikivie:1980hm} and the $U(3)^5$ flavour symmetry of the gauge sector~\cite{Chivukula:1987py,DAmbrosio:2002ex}, are broken by~other SM interactions and are therefore not preserved by the RG evolution in the~SMEFT~\cite{Jenkins:2013zja,Jenkins:2013wua,Alonso:2013hga}. In particular, the top-quark Yukawa coupling breaks both custodial and flavour symmetry, whereas the hypercharge gauge coupling~$g_Y$ breaks custodial symmetry but respects flavour universality. Consequently, a theory that is custodially symmetric and flavour universal at the scale~$\Lambda$ generically flows to an effective field theory~(EFT) at the EW scale in which custodial symmetry is violated and flavour non-universal interactions, including FCNCs, are induced~\cite{Brod:2014hsa}. See~also~\cite{deBlas:1507.00757,Garosi:2310.00047,Allwicher:2023aql,Stefanek:2024kds,Haisch:2026eyq} for other relevant discussions.

To illustrate this mechanism, we impose the boundary condition~\eqref{eq:Zbbcus} at the scale~$\Lambda$, allow for a non-zero Wilson coefficient of the operator
\beq
Q_{Hu} = \big(H^\dagger i\overleftrightarrow{D}_\mu H\big) \big(\bar u_3 \gamma^\mu u_3\big) \,,
\label{eq:QHu}
\eeq
which modifies the tree-level coupling of the $Z$ boson to right-handed top quarks but not the $Zb\bar b$ couplings, and assume that no custodial-symmetry-violating Higgs operator is present~at~$\Lambda$, i.e.
\beq
C_{Hq}^{(1)}(\Lambda) = -C_{Hq}^{(3)}(\Lambda) = C_q \,, \qquad C_{Hu}(\Lambda) = C_u \,, \qquad C_{HD}(\Lambda) = 0 \,.
\label{eq:BCexample}
\eeq
Here $C_{HD}$ is the Wilson coefficient of the operator
\beq
Q_{HD} = \big|H^\dagger D_\mu H\big|^2 \,,
\label{eq:QHD}
\eeq
which gives rise to the Peskin-Takeuchi~$T$ parameter~\cite{Peskin:1990zt,Peskin:1991sw}. Keeping only the terms proportional to the top-quark Yukawa coupling, the relevant one-loop RG~equations~(RGEs) are given by~\cite{Jenkins:2013wua}
\beq
\frac{d}{d\ln\mu} \begin{pmatrix} C_{Hq}^{(1)} \\[1mm] C_{Hq}^{(3)} \\[1mm] C_{Hu} \\[1mm] C_{HD} \end{pmatrix} = \frac{y_t^2}{16\pi^2} \begin{pmatrix} 10 & -9 & -1 & \frac{1}{2} \\[1mm] -3 & 8 & 0 & 0 \\[1mm] -2 & 0 & 14 & -1 \\[1mm] 24 & 0 & -24 & 12 \end{pmatrix} \begin{pmatrix} C_{Hq}^{(1)} \\[1mm] C_{Hq}^{(3)} \\[1mm] C_{Hu} \\[1mm] C_{HD} \end{pmatrix} + \ldots \,,
\label{eq:RGEexample}
\eeq
where $\mu$ denotes the renormalisation scale, $y_t = \sqrt{2}\, m_t(\mu)/v$ is the top-quark Yukawa coupling with $m_t(\mu)$ the $\overline{\rm MS}$ top-quark mass, such that $y_t(m_t) \simeq 0.94$, and the ellipsis represents contributions from other Wilson coefficients as well as terms proportional to the gauge couplings. Three things stand out in~\eqref{eq:RGEexample}. First, the singlet and triplet operators~$Q_{Hq}^{(1)}$ and~$Q_{Hq}^{(3)}$ mix at one loop with different strengths, so that the relation~\eqref{eq:Zbbcus} is not preserved under RG~evolution. Second,~$Q_{Hq}^{(1)}$ and $Q_{Hu}$ mix into the custodial-symmetry-violating operator~$Q_{HD}$. This mixing is allowed because the top-quark Yukawa coupling, which splits the masses of the top and bottom quarks, itself breaks custodial symmetry. Third, the two contributions to $C_{HD}$ enter with opposite signs. For $C_{Hq}^{(1)} = C_{Hu}$, the singlet operators couple the Higgs current $H^\dagger i\overleftrightarrow{D}_\mu H$ to the vector current of the top quark, whose two-point function vanishes at zero momentum, so that no custodial-symmetry violation is induced at this order.

\begin{figure}[t!]
\centering
\includegraphics[width=\textwidth]{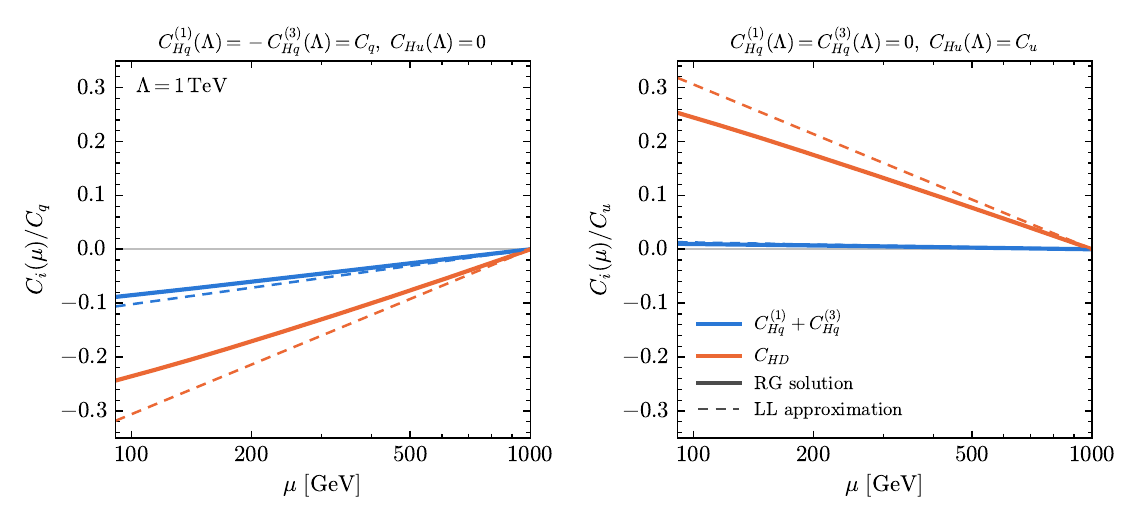}
\vspace{-6mm}
\caption{RG~flow of $C_{Hq}^{(1)} + C_{Hq}^{(3)}$ (blue) and $C_{HD}$ (orange) from the scale $\Lambda = 1\,{\rm TeV}$ down to $m_Z$ for the boundary condition~\eqref{eq:BCexample}. The left panel shows the flow per unit~$C_q$ for $C_u = 0$, while the right panel shows it per unit~$C_u$ for $C_q = 0$. The result for general $C_q$ and $C_u$ is the sum of the two. The~solid curves show the numerical solution of~\eqref{eq:RGEexample} with a running top-quark Yukawa coupling, while the dashed curves correspond to the LL approximation~\eqref{eq:LLexample} with $y_t = y_t(m_t)$. Only terms proportional to $y_t^2$ are included.}
\label{fig:rgflow}
\end{figure}

In the leading-logarithmic~(LL) approximation, which keeps only the terms linear in the large logarithm
\beq
L = \ln \frac{\Lambda}{\mu_W} \,,
\label{eq:LL}
\eeq
with $\mu_W$ the EW scale, solving~\eqref{eq:RGEexample} with the boundary condition~\eqref{eq:BCexample} gives
\beq
\begin{gathered}
C_{Hq}^{(1)}(\mu_W) + C_{Hq}^{(3)}(\mu_W) \simeq -\frac{y_t^2}{16\pi^2} \left( 8 \hspace{0.25mm} C_q - C_u \right) L \,, \\[2mm]
C_{HD}(\mu_W) \simeq -\frac{24\hspace{0.25mm}y_t^2}{16\pi^2} \left( C_q - C_u \right) L \,.
\end{gathered}
\label{eq:LLexample}
\eeq
Both quantities vanish at the scale~$\Lambda$ but are generated by the RG~flow. Inserting~\eqref{eq:LLexample} into~\eqref{eq:dgLb} and into the tree-level expression for the $T$ parameter, one finds
\beq
\begin{gathered}
\delta g_L^b \simeq -\frac{\epsilon}{2} \left( C_{Hq}^{(1)}(\mu_W) + C_{Hq}^{(3)}(\mu_W) \right) \simeq \frac{y_t^2}{32\pi^2}\, \epsilon \left( 8 \hspace{0.25mm} C_q - C_u \right) L \,, \\[2mm]
\alpha \hspace{0.25mm} T = -\frac{\epsilon}{2} \, C_{HD}(\mu_W) \simeq \frac{12\hspace{0.25mm}y_t^2}{16\pi^2}\, \epsilon \left( C_q - C_u \right) L \,,
\end{gathered}
\label{eq:dgLbTexample}
\eeq
in agreement with the $y_t^2$-enhanced terms found in~\cite{Brod:2014hsa}. Here $\alpha$ denotes the electromagnetic fine-structure constant at the EW scale, $\alpha(m_Z) \simeq 1/128$. Compared to~$C_q$, the Wilson coefficient~$C_u$ thus enters $\delta g_L^b$ with a relative weight of only $-1/8$, but it enters $T$ with the same weight and opposite sign, so that the $y_t^2$-enhanced contribution to $T$ cancels for~$C_u = C_q$. For $\Lambda = 1\,{\rm TeV}$ and $\mu_W = m_Z \simeq 91.2 \, {\rm GeV}$, the relations~\eqref{eq:dgLbTexample} give
\beq
\delta g_L^b \simeq \left( 3.2 \hspace{0.25mm} C_q - 0.4 \hspace{0.25mm} C_u \right) \cdot 10^{-3} \,, \qquad T \simeq 1.2 \left( C_q - C_u \right) .
\label{eq:dgLbTnumbers}
\eeq
The numerical solution of~\eqref{eq:RGEexample} with a running top-quark Yukawa coupling, shown in~Figure~\ref{fig:rgflow}, reduces these values by about 15\% to 25\%. Since $R_b$ probes $\delta g_L^b$ at the level of~$10^{-3}$ and global EW fits constrain $T$ at the level of $10^{-1}$~\cite{ParticleDataGroup:2026aaa}, the RG-induced effects alone restrict~$|C_q|$ and $|C_u|$ to values well below one for $\Lambda = 1\,{\rm TeV}$, unless $C_u \simeq C_q$. This holds even though the boundary condition~\eqref{eq:BCexample} is custodially symmetric in the $Zb\bar b$ sector.

Because $q_3$ contains $V_{3i}\,d_{Li}$, the same RG~effect also generates flavour-changing $Z\bar d_i d_j$ couplings, namely
\beq
\delta g_L^{ij} \simeq -\frac{\epsilon}{2} \left( C_{Hq}^{(1)}(\mu_W) + C_{Hq}^{(3)}(\mu_W) \right) V_{3i}^\ast V_{3j} \,, \qquad i \neq j \,.
\label{eq:dgLij}
\eeq
A prominent example is the rare decay $B_s \to \mu^+ \mu^-$, which is mediated within the SM by $Z$-penguin and box diagrams that are encoded in the loop function~$Y$~\cite{Buchalla:1995vs,Buras:1998raa}. The induced $Z\bar s b$~vertex shifts this function by~\cite{Brod:2014hsa}
\beq
\Delta Y \simeq -\frac{4\pi^2}{g_L^2}\, \epsilon \left( C_{Hq}^{(1)}(\mu_W) + C_{Hq}^{(3)}(\mu_W) \right) \simeq \frac{y_t^2}{4\hspace{0.25mm}g_L^2}\, \epsilon \left( 8 \hspace{0.25mm} C_q - C_u \right) L \,,
\label{eq:DeltaY}
\eeq
where the second relation follows from~\eqref{eq:LLexample}. Since ${\rm BR}(B_s \to \mu^+\mu^-) \propto |Y + \Delta Y|^2$, one obtains
\beq
\frac{\Delta {\rm BR}(B_s \to \mu^+\mu^-)}{{\rm BR}(B_s \to \mu^+\mu^-)} \simeq \frac{2\hspace{0.25mm}\Delta Y}{Y} \simeq \frac{y_t^2}{2\hspace{0.25mm}g_L^2 \hspace{0.25mm} Y}\, \epsilon \left( 8 \hspace{0.25mm} C_q - C_u \right) L \,,
\label{eq:DBsmumu}
\eeq
with $Y \simeq 0.96$ denoting the SM value of the $Y$ function at next-to-leading order~(NLO) in QCD~\cite{Buchalla:1992zm,Buchalla:1993bv,Misiak:1999yg,Buchalla:1998ba}. Next-to-next-to-leading order~(NNLO)~QCD and higher-order EW corrections~\cite{Bobeth:2013uxa,Hermann:2013kca,Bobeth:2013tba} change this value only at the percent level, which is irrelevant for the estimates given below. For~$\Lambda = 1\,{\rm TeV}$ and $\mu_W = 160\,{\rm GeV}$, the relation~\eqref{eq:DBsmumu} gives a relative shift of about~$0.96\,C_q - 0.12\,C_u$. Since both the measurement~\cite{ParticleDataGroup:2026aaa,ATLAS:2018cur,LHCb:2021awg,LHCb:2021vsc,CMS:2022mgd} and the SM prediction~\cite{Bobeth:2013uxa,Czaja:2024xxx} of ${\rm BR}(B_s \to \mu^+\mu^-)$ have uncertainties below the 10\% level, the loop-induced FCNC alone restricts~$|C_q|$ to values of order $0.1$, comparable to the bound from the $T$~parameter, whereas the sensitivity to $C_u$ is weaker by about an order of magnitude. Analogous effects arise in $K \to \pi \nu \bar\nu$, where the corresponding loop function~$X$~\cite{Buchalla:1995vs,Buras:1998raa} receives the same $y_t^2$-enhanced shift, $\Delta X \simeq \Delta Y$~\cite{Brod:2014hsa}.

\section{Model-independent analysis}
\label{sec:modelindependent}

Based on the results of~Section~\ref{sec:anatomy}, our model-independent analysis includes the operators
\beq
Q_{Hq}^{(1)} \,, \qquad Q_{Hq}^{(3)} \,, \qquad Q_{Hu} \,, \qquad Q_{tW} \,, \qquad Q_{tB} \,.
\label{eq:basisMI}
\eeq
Apart from $Q_{bW}$ and $Q_{Htb}$, these are all the operators that modify the couplings of the top~quark to the EW gauge bosons at tree~level. The $Wtb$ vertex receives contributions from~$Q_{Hq}^{(3)}$ and $Q_{tW}$, while the $Zt\bar t$ couplings are affected by all five operators. The~dipole operators $Q_{tW}$ and $Q_{tB}$ also generate an anomalous $\gamma t\bar t$ coupling. In addition, $Q_{Hq}^{(1)}$ and~$Q_{Hq}^{(3)}$ modify the $Zb\bar b$ couplings and induce FCNCs. Although $Q_{tB}$ does not contribute to top-quark decays, it has to be included together with $Q_{tW}$. The two operators mix under~RG~evolution, and both contribute to $B \to X_s\gamma$, as can be seen from~\eqref{eq:Bsgamma}. Moreover,~the~$t\bar t\gamma$ and~$t\bar t Z$ dipole couplings depend only on the combinations
\beq
C_{t\gamma} = s_w \hspace{0.25mm} C_{tW} + c_w\hspace{0.25mm} C_{tB} \,, \qquad C_{tZ} = c_w \hspace{0.25mm} C_{tW} - s_w \hspace{0.25mm} C_{tB} \,,
\label{eq:CtgammaCtZ}
\eeq
so that setting $C_{tB} = 0$ would impose an artificial relation between them. Both dipole operators furthermore mix at one loop into the operator
\beq
Q_{HWB} = H^\dagger \tau^I H \hspace{0.25mm} W^I_{\mu\nu} B^{\mu\nu} \,,
\label{eq:QHWB}
\eeq
which contributes to the Peskin-Takeuchi~$S$ parameter, meaning that EWPOs also constrain~$C_{tW}$ and~$C_{tB}$. The operators~$Q_{bW}$ and $Q_{Htb}$ are omitted, since the $B \to X_s\gamma$ bounds derived in~Section~\ref{sec:bsgamma} render their effects in all other observables negligible. Operators~that do not involve the top quark are not considered either, as they are unrelated to the EW interactions of the top quark~(see, however, the discussion at the end of~Section~\ref{sec:numerics}). Finally,~we do not include the chromomagnetic dipole operator, the top-quark Yukawa operator or four-fermion operators, since they contribute to the top-quark decay observables considered here only beyond tree~level~\cite{Boughezal:2019xpp,Haisch:2024wnw}. Some~of these operators contribute to the top-quark production cross sections considered below already at tree~level. Since these cross sections play only a minor role in constraining the Wilson~coefficients of the operators~\eqref{eq:basisMI}, see~Section~\ref{sec:numerics}, we neglect such contributions.

Following Section~\ref{sec:RGeffects}, we impose the boundary condition~\eqref{eq:BCexample} at the scale~$\Lambda$. The~analysis then depends on the four Wilson coefficients
\beq
C_q \,, \qquad C_u \,, \qquad C_{tW} \,, \qquad C_{tB} \,,
\label{eq:parametersMI}
\eeq
all defined at~$\Lambda$. These Wilson coefficients are evolved to the scales at which the observables are evaluated using the complete one-loop SMEFT anomalous dimensions~\cite{Jenkins:2013zja,Jenkins:2013wua,Alonso:2013hga}, which include gauge, top-quark Yukawa and Higgs self-coupling contributions. In the anomalous dimensions, the SM couplings are fixed to $y_t = 0.935$, $g_L = 0.648$, $g_Y = 0.358$, $g_s = 1.165$ and $\lambda = 0.13$, i.e.~their running is neglected, since it affects the results only beyond~LL~accuracy. The EWPOs are evaluated at $\mu_Z = m_Z$, while for the top-quark and flavour observables we use $\mu_t = 160 \, {\rm GeV}$. In the numerical analysis presented below, the one-loop~RGEs are solved exactly. To show how sensitive each observable is, we also present the corresponding LL results in the following, i.e.~we keep only terms linear in the logarithms $L_Z = \ln \left( \Lambda/\mu_Z \right)$ and $L_t = \ln \left( \Lambda/\mu_t \right)$, as well as only terms linear in the Wilson~coefficients.

\subsection{Pocket formulae}
\label{sec:pocket}

For the top-quark decay observables, we obtain
\beq
\begin{gathered}
\frac{\Delta\Gamma_t}{\Gamma_t} \simeq \epsilon \, \Big[ \left( -2 + 0.102 \hspace{0.25mm} L_t \right) C_q + \left( -2.83 + 0.143 \hspace{0.25mm} L_t \right) C_{tW} \Big] \,, \\[2mm]
\Delta F_0 = -\Delta F_L \simeq \epsilon \left( 0.989 - 0.0500 \hspace{0.25mm} L_t \right) C_{tW} \,.
\end{gathered}
\label{eq:LLtopdecay}
\eeq
The $C_q$ terms follow from~\eqref{eq:DGammat} with $C_{Hq}^{(3)} = -C_q$. Since they arise from a rescaling of~$V_{tb}$, they are not affected by QCD corrections. The $C_{tW}$ terms include the NLO~QCD corrections to the interference~\cite{Zhang:2014rja}, normalised to the SM width at NNLO in QCD~\cite{Gao:2012ja,Brucherseifer:2013iv}. These~corrections change the leading-order~(LO) coefficients by $+3\%$ in $\Gamma_t$ and $-2\%$ in~$F_0$. For~$\Lambda = 1 \, {\rm TeV}$, i.e.~$L_t \simeq 1.8$, the RG~evolution reduces all~$L_t$-independent coefficients by about 9\%. There is no dependence on~$C_u$, since~$Q_{Hu}$ does not mix into $Q_{Hq}^{(3)}$. The Wilson coefficient $C_{tB}$ enters only through its numerically negligible mixing~into~$C_{tW}$.

As the boundary condition~\eqref{eq:BCexample} keeps the $Zb\bar b$ couplings SM-like and neither $Q_{Hu}$ nor the dipole operators enter the EWPOs at tree~level, all EWPO effects arise from RG~mixing:
\begin{align}
\frac{\Delta m_W}{m_W} & \simeq \epsilon \hspace{0.25mm} L_Z \left( 0.046 \hspace{0.25mm} C_q - 0.046 \hspace{0.25mm} C_u + 0.0166 \hspace{0.25mm} C_{tW} + 0.0181 \hspace{0.25mm} C_{tB} \right) , \label{eq:LLmW} \\[2mm]
\frac{\Delta s^2_{\rm eff}}{s^2_{\rm eff}} & \simeq \epsilon \hspace{0.25mm} L_Z \left( -0.0885 \hspace{0.25mm} C_q + 0.0883 \hspace{0.25mm} C_u - 0.0719 \hspace{0.25mm} C_{tW} - 0.0781 \hspace{0.25mm} C_{tB} \right) , \label{eq:LLs2eff} \\[2mm]
\frac{\Delta\Gamma_Z}{\Gamma_Z} & \simeq \epsilon \hspace{0.25mm} L_Z \left( 0.0672 \hspace{0.25mm} C_q - 0.0861 \hspace{0.25mm} C_u + 0.0176 \hspace{0.25mm} C_{tW} + 0.0191 \hspace{0.25mm} C_{tB} \right) , \label{eq:LLGammaZ} \\[2mm]
\Delta R_b & \simeq \epsilon \hspace{0.25mm} L_Z \left( -0.0238 \hspace{0.25mm} C_q + 0.00294 \hspace{0.25mm} C_u - 0.00066 \hspace{0.25mm} C_{tW} - 0.00071 \hspace{0.25mm} C_{tB} \right) , \label{eq:LLRb} \\[2mm]
\Delta A_b & \simeq \epsilon \hspace{0.25mm} L_Z \left( 0.00424 \hspace{0.25mm} C_q - 0.0122 \hspace{0.25mm} C_u + 0.0106 \hspace{0.25mm} C_{tW} + 0.0115 \hspace{0.25mm} C_{tB} \right) , \label{eq:LLAb}
\end{align}
where $s^2_{\rm eff}$ is the effective leptonic weak mixing angle, $\Gamma_Z$ the total $Z$-boson width and $A_b$~the $b$-quark asymmetry parameter. The mixing angle $s^2_{\rm eff}$ is defined through the ratio of the vector and axial-vector $Z$-boson couplings to charged leptons, and $A_b$ is extracted from the forward-backward asymmetries measured at LEP and SLD. For $\Lambda = 1 \, {\rm TeV}$ one has~$L_Z \simeq 2.4$. The $C_q$ and $C_u$ terms arise from the mixing into $Q_{HD}$ and from the RG-induced shift of $g_L^b$, which dominates $\Delta R_b$. The dipoles enter only via $Q_{HWB}$, i.e.~the~$S$~parameter, so that the EWPOs constrain only the linear combination~$C_{tW} + 1.09 \hspace{0.25mm} C_{tB}$.

For the flavour observables, we obtain
\begin{align}
\frac{\Delta{\rm BR}(B\to X_s\gamma)}{{\rm BR}(B\to X_s\gamma)} & \simeq \epsilon \, \Big[ \left( 2.46 - 0.126 \hspace{0.25mm} L_t \right) C_q \nonumber \\[1mm] 
&\quad+ \left( 0.806+ 1.68 \hspace{0.25mm} L_t \right) C_{tW} + \left( 2.90 - 3.33 \hspace{0.25mm} L_t \right) C_{tB} \Big] , \label{eq:LLbsg} \\[2mm]
\frac{\Delta{\rm BR}(B_s\to\mu^+\mu^-)}{{\rm BR}(B_s\to\mu^+\mu^-)} & \simeq \epsilon \hspace{0.25mm} L_t \left( 11.7 \hspace{0.25mm} C_q - 1.07 \hspace{0.25mm} C_u \right) , \label{eq:LLBsmumu} \\[2mm]
\frac{\Delta{\rm BR}(K^+\to\pi^+\nu\bar\nu)}{{\rm BR}(K^+\to\pi^+\nu\bar\nu)} & \simeq \epsilon \hspace{0.25mm} L_t \left( 5.30 \hspace{0.25mm} C_q - 0.487 \hspace{0.25mm} C_u \right) , \label{eq:LLKp} \\[2mm]
\frac{\Delta{\rm BR}(K_L\to\pi^0\nu\bar\nu)}{{\rm BR}(K_L\to\pi^0\nu\bar\nu)} & \simeq \epsilon \hspace{0.25mm} L_t \left( 7.56 \hspace{0.25mm} C_q - 0.695 \hspace{0.25mm} C_u \right) , \label{eq:LLKL}
\end{align}
where the $L_t$-independent terms in ${\rm BR}(B \to X_s \gamma)$ correspond to the one-loop matching corrections of~Section~\ref{sec:anatomy}, which do not depend on~$C_u$. The $L_t$-dependent dipole terms instead stem mainly from the $b \to s$ dipole operators that $Q_{tW}$ and $Q_{tB}$ induce under RG~evolution. As discussed below~\eqref{eq:Bsgamma}, these operators contribute to~$Q_7$ at tree~level, and we assume them to vanish at the scale~$\Lambda$. Already for $\Lambda = 1 \, {\rm TeV}$, i.e.~$L_t \simeq 1.8$, their contributions exceed the matching corrections. Since they enter with opposite signs for $C_{tW}$ and $C_{tB}$, the radiative decay $B \to X_s \gamma$ then mainly probes the combination $C_{tW} - 0.8 \hspace{0.25mm} C_{tB}$, which is nearly orthogonal to the combination $C_{tW} + 1.09 \hspace{0.25mm} C_{tB}$ constrained by the EWPOs. The~rare~decays $B_s \to \mu^+ \mu^-$ and $K \to \pi \nu \bar \nu$ instead arise from the flavour-changing $Z \bar d_i d_j$ couplings induced by~RG~mixing. Since we do not include non-logarithmic one-loop matching corrections~\cite{Brod:2014hsa}, they are pure~LL~effects in our approximation. Their~$C_q$~terms, like that in $\Delta R_b$, exceed the~$y_t^2$-enhanced estimates of~Section~\ref{sec:RGeffects} by 35\% to 40\%. This difference arises from contributions proportional to~$g_L^2$ in the RG evolution of the sum $C_{Hq}^{(1)} + C_{Hq}^{(3)}$, whereas the~$C_u$ terms agree with these estimates. All three modes depend on the same combination~$C_q - 0.09 \hspace{0.25mm} C_u$, so that their shifts are strongly correlated. The~different coefficients just reflect the different normalisations of the SM amplitudes and, in the case of~$K^+ \to \pi^+ \nu \bar \nu$, the charm-quark contribution~\cite{Buras:2005gr,Buras:2006gb}. 

Finally, for the $t\bar t X$ and single-top production cross sections we find
\begin{align}
\frac{\Delta\sigma_{t\bar tZ}}{\sigma_{t\bar tZ}} & \simeq \epsilon \, \Big[ \left( -3.35 + 0.272 \hspace{0.25mm} L_t \right) C_q + \left( 1.08 - 0.0942 \hspace{0.25mm} L_t \right) C_u \nonumber \\
& \quad + \left( 0.0494 - 0.0025 \hspace{0.25mm} L_t \right) C_{tW} + \left( -0.0273 + 0.0018 \hspace{0.25mm} L_t \right) C_{tB} \Big] , \label{eq:LLttZ} \\[2mm]
\frac{\Delta\sigma_{t\bar tW}}{\sigma_{t\bar tW}} & \simeq \epsilon \, \Big[ \left( -0.0327 + 0.0023 \hspace{0.25mm} L_t \right) C_q + \left( -0.0059 + 0.0004 \hspace{0.25mm} L_t \right) C_u \nonumber \\
& \quad + \left( -0.214 + 0.0108 \hspace{0.25mm} L_t \right) C_{tW} \Big] , \label{eq:LLttW} \\[2mm]
\frac{\Delta\sigma_{t\bar t\gamma}}{\sigma_{t\bar t\gamma}} & \simeq \epsilon \, \Big[ \left( -0.029 + 0.0016 \hspace{0.25mm} L_t \right) C_q + \left( -0.253 + 0.0126 \hspace{0.25mm} L_t \right) C_{tW} \nonumber \\
& \quad + \left( -0.322 + 0.0211 \hspace{0.25mm} L_t \right) C_{tB} \Big] , \label{eq:LLttgamma} \\[2mm]
\frac{\Delta\sigma_{tj}}{\sigma_{tj}} & \simeq \epsilon \, \Big[ \left( -2 + 0.102 \hspace{0.25mm} L_t \right) C_q + \left( -0.664 + 0.0335 \hspace{0.25mm} L_t \right) C_{tW} \Big] , \label{eq:LLtj} \\[2mm]
\frac{\Delta\sigma_{tW}}{\sigma_{tW}} & \simeq \epsilon \, \Big[ \left( -2 + 0.102 \hspace{0.25mm} L_t \right) C_q + \left( 1.25 - 0.0631 \hspace{0.25mm} L_t \right) C_{tW} \Big] . \label{eq:LLtW}
\end{align}
The $L_t$-independent terms are based on the LO results of~\cite{Aguilar-Saavedra:2018ksv}, converted to the Warsaw-basis sign convention for the dipole operators and, where available, rescaled to NLO~QCD by the ratio of the SMEFT and SM $K$-factors~\cite{BessidskaiaBylund:2016jvp}. For $\sigma_{tj}$ and for the accidentally small dipole interference in $\sigma_{t\bar tZ}$ we directly use the inclusive NLO results of~\cite{deBeurs:2018pvs} and~\cite{Rontsch:2014cca,Rontsch:2015una,BessidskaiaBylund:2016jvp}, respectively. For $\sigma_{t\bar tW}$ and $\sigma_{tW}$, we keep the LO ratios, i.e.~we do not include the NLO~QCD corrections to the $tW$ interference terms computed in~\cite{Zhang:2016omx}. Among the $t\bar tX$ processes, only~$\sigma_{t\bar tZ}$ has an~$\mathcal{O}(1)$ sensitivity to $C_q$ and~$C_u$. These Wilson coefficients modify the left- and right-handed~$Zt\bar t$~couplings, which are proportional to $C_{Hq}^{(1)} - C_{Hq}^{(3)} = 2 \hspace{0.25mm} C_q$ and $C_{Hu} = C_u$, respectively. The~$C_q$ dependence of $\sigma_{tj}$ and $\sigma_{tW}$ coincides with that of~$\Gamma_t$, as in all three cases it originates from the rescaling of~$V_{tb}$. The Wilson coefficient $C_{tW}$, in contrast, enters the two single-top channels with opposite signs. The~cross sections $\sigma_{t\bar tW}$ and $\sigma_{t\bar t\gamma}$ are mainly sensitive to the dipole operators. Note that~\eqref{eq:LLttZ}--\eqref{eq:LLtW} keep only the interference with the~SM, whereas the numerical analysis also includes terms quadratic in the Wilson coefficients. These are particularly important for the dipole contributions to~$\sigma_{t\bar tZ}$, where the interference is accidentally~small.

Together, the observables in~\eqref{eq:LLtopdecay}--\eqref{eq:LLtW} complement each other well. Top-quark decay and single-top production probe $C_q$ and $C_{tW}$ at tree~level, $t\bar tZ$ is the only tree-level probe of~$C_u$, and $B \to X_s \gamma$ and $t\bar t\gamma$ provide sensitivity to~$C_{tB}$. The EWPOs and the rare decays, in contrast, are affected only through RG~effects. These effects are loop suppressed but logarithmically enhanced, and given the experimental precision they still lead to relevant constraints.	

\subsection{Numerical analysis}
\label{sec:numerics}

The SM predictions and the measurements of the observables included in our analysis are collected in~Table~\ref{tab:inputs}. For each observable we write the theory prediction as $O_i = O_i^{\rm SM} \left( 1 + \Delta O_i/O_i^{\rm SM} \right)$, or $O_i = O_i^{\rm SM} + \Delta O_i$ for $R_b$, $A_b$, $F_0$ and $F_L$, where $O_i^{\rm SM}$ is the SM prediction given in the table, and $\Delta O_i$ is obtained from the exact solution of the one-loop~RGEs together with the matching corrections discussed in~Section~\ref{sec:anatomy}. For the top-quark production cross sections we include, in addition to the interference with the~SM, the terms quadratic in the Wilson coefficients, while all other observables are treated at linear~order. As described in~Section~\ref{sec:pocket}, the SMEFT corrections to the top-quark observables are normalised to NLO~QCD wherever such results are available. We then construct the~$\chi^2$~function
\beq
\chi^2 = \sum_i \frac{\big( O_i - O_i^{\rm exp} \big)^2}{\sigma_{i,{\rm exp}}^2 + \sigma_{i,{\rm th}}^2} \,,
\label{eq:chi2}
\eeq
where $\sigma_{i,{\rm exp}}$ and $\sigma_{i,{\rm th}}$ denote the experimental and SM uncertainties, respectively. In the case of asymmetric uncertainties, the upper or lower error is used depending on the sign of~$O_i - O_i^{\rm exp}$, and the correlation between $F_0$ and $F_L$ is taken into account. Apart from this, we neglect correlations between the measurements and between the SM predictions, and treat all uncertainties as Gaussian. This simplified treatment is adequate for the percent-level effects of interest here, but would have to be refined in a dedicated precision~fit. The~SM gives $\chi^2_{\rm SM} = 10.0$ for the 16 observables of~Table~\ref{tab:inputs}, so it describes the data well.

\begin{figure}[t!]
\centering
\includegraphics[width=\textwidth]{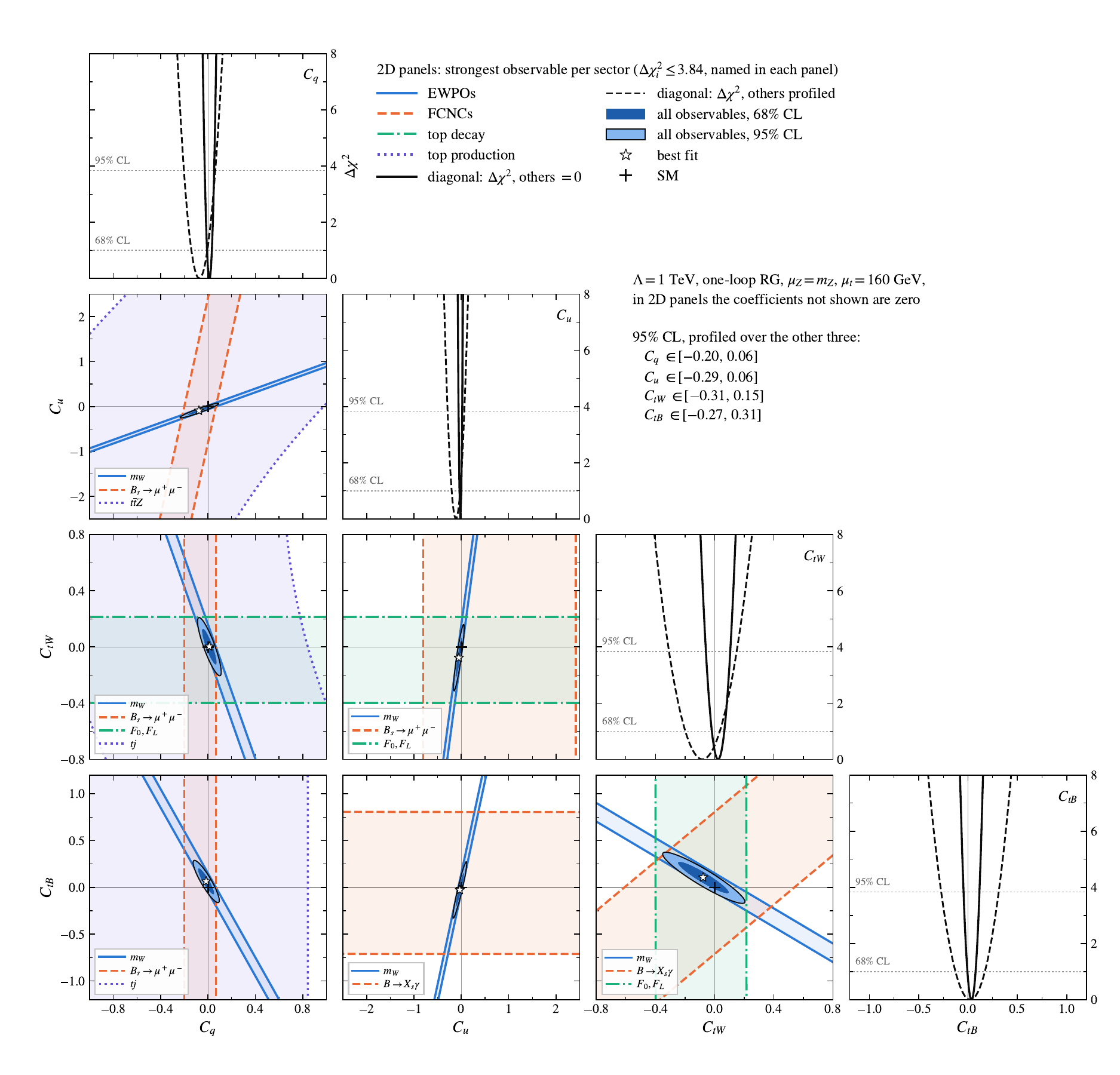}
\vspace{-8mm}
\caption{Constraints on $C_q$, $C_u$, $C_{tW}$ and $C_{tB}$ at $\Lambda = 1 \, {\rm TeV}$, using one-loop RG evolution to $\mu_Z = m_Z$ (EWPOs) and $\mu_t = 160 \, {\rm GeV}$ (flavour and top-quark observables). Off-diagonal panels: two-dimensional planes with the remaining Wilson coefficients set to zero. The coloured bands show the 95\%~CL region $\Delta \chi^2_i \leq 3.84$ of the most constraining observable in each sector: EWPOs (solid blue), FCNCs~(dashed orange), top-quark decay (dash-dotted green) and top-quark production (dotted purple). The dark and light blue areas are the 68\%~CL and 95\%~CL regions of the combined fit, $\Delta \chi^2 \leq 2.30$ and $\Delta \chi^2 \leq 5.99$, and the star and cross mark the best~fit and the SM. Diagonal panels: $\Delta \chi^2$ as a function of one Wilson coefficient, with the others set to zero (solid) or profiled (dashed).}
\label{fig:triangle}
\end{figure}

The results of our fit for $\Lambda = 1 \, {\rm TeV}$ are shown in~Figure~\ref{fig:triangle}. In the $C_q\hspace{0.25mm}$--$\hspace{0.25mm}C_u$ plane, the constraints from $m_W$, which probes $T \propto C_q - C_u$, and from $B_s \to \mu^+ \mu^-$, which probes $C_q - 0.09 \hspace{0.25mm} C_u$, intersect at a sizeable angle, so that their combination closes the flat directions of the individual sectors. The Wilson coefficient $C_{tW}$ is bounded directly by the $W$-boson helicity fractions, whereas $m_W$ constrains only the combination $C_{tW} + 1.09 \hspace{0.25mm} C_{tB}$, and $B \to X_s \gamma$ provides the complementary constraint on the combination $C_{tW} - 0.8 \hspace{0.25mm} C_{tB}$. In~most planes the strongest bounds come from loop-induced effects in the EWPOs and FCNCs. The helicity fractions are competitive for $C_{tW}$, while direct top-production measurements are subleading. The best~fit of the combined analysis is located at
\beq
C_q = -0.07 \,, \qquad C_u = -0.11 \,, \qquad C_{tW} = -0.08 \,, \qquad C_{tB} = 0.02 \,,
\label{eq:bestfit}
\eeq
with $\chi^2_{\rm min} = 7.1$. The corresponding improvement $\Delta \chi^2 = 2.8$ for four degrees of freedom is not significant. Profiling over the remaining Wilson coefficients, we obtain the 95\%~confidence level~(CL) intervals
\beq
\begin{gathered}
C_q \in [-0.20, 0.06] \,, \qquad C_u \in [-0.29, 0.06] \,, \\[2mm]
C_{tW} \in [-0.31, 0.15] \,, \qquad C_{tB} \in [-0.27, 0.31] \,.
\end{gathered}
\label{eq:intervals95}
\eeq
These intervals are between about three and four and a half times wider than those obtained when only a single Wilson coefficient is switched on, namely $C_q \in [-0.03, 0.05]$, $C_u \in [-0.06, 0.02]$, $C_{tW} \in [-0.06, 0.11]$ and $C_{tB} \in [-0.05, 0.12]$, reflecting the correlations among the four Wilson coefficients. Using the LL approximation instead of the exact solution of the one-loop~RGEs changes the bounds~\eqref{eq:intervals95} by at most about 10\%.

\begin{table}[t!]
\centering
\small
\renewcommand{\arraystretch}{1.25}
\begin{tabular}{lcc}
\hline\hline
Observable & SM prediction & Measurement \\
\hline
\multicolumn{3}{l}{\textit{Top-quark decay}} \\
$\Gamma_t$ [GeV] & $1.322 \pm 0.010$~\cite{Gao:2012ja,Brucherseifer:2013iv} & $1.42^{+0.19}_{-0.15}$~\cite{ParticleDataGroup:2026aaa} \\
$F_0$ & $0.687 \pm 0.005$~\cite{Czarnecki:2010gb} & $0.689 \pm 0.009$~\cite{ATLAS-CMS:2005.03799,ATLAS:2209.14903} \\
$F_L$ & $0.311 \pm 0.005$~\cite{Czarnecki:2010gb} & $0.317 \pm 0.007$~\cite{ATLAS-CMS:2005.03799,ATLAS:2209.14903} \\
\hline
\multicolumn{3}{l}{\textit{EWPOs}} \\
$m_W$ [GeV] & $80.3529 \pm 0.0054$~\cite{Reina:2511.16534} & $80.3625 \pm 0.0077$~\cite{ParticleDataGroup:2026aaa} \\
$s^2_{\rm eff}$ & $0.231523 \pm 0.000057$~\cite{Reina:2511.16534} & $0.23153 \pm 0.00016$~\cite{ALEPH:2005ab} \\
$\Gamma_Z$ [GeV] & $2.49466 \pm 0.00054$~\cite{Reina:2511.16534} & $2.4955 \pm 0.0023$~\cite{ALEPH:2005ab,Voutsinas:1908.01704,Janot:1912.02067} \\
$R_b$ & $0.21588 \pm 0.00010$~\cite{Reina:2511.16534} & $0.21629 \pm 0.00066$~\cite{ALEPH:2005ab} \\
$A_b$ & $0.93474 \pm 0.00004$~\cite{Reina:2511.16534} & $0.923 \pm 0.020$~\cite{ALEPH:2005ab} \\
\hline
\multicolumn{3}{l}{\textit{FCNCs}} \\
${\rm BR}(B \to X_s \gamma) \cdot 10^4$ & $3.54 \pm 0.14$~\cite{Misiak:2608.29863} & $3.49 \pm 0.19$~\cite{ParticleDataGroup:2026aaa} \\
${\rm BR}(B_s \to \mu^+ \mu^-) \cdot 10^9$ & $3.64 \pm 0.12$~\cite{Czaja:2024xxx} & $3.34 \pm 0.27$~\cite{ATLAS:2018cur,LHCb:2021awg,LHCb:2021vsc,CMS:2022mgd,Czaja:2024xxx} \\
${\rm BR}(K^+ \to \pi^+ \nu \bar \nu) \cdot 10^{11}$ & $7.73 \pm 0.61$~\cite{Brod:2105.02868} & $9.6^{+1.9}_{-1.8}$~\cite{NA62:2607.16413} \\
\hline
\multicolumn{3}{l}{\textit{Top-quark production at $\sqrt{s} = 13 \, {\rm TeV}$}} \\
$\sigma_{t\bar tZ}$ [pb] & $0.86 \pm 0.08$~\cite{Kulesza:2001.03031} & $0.89 \pm 0.05$~\cite{CMS:2019too,ATLAS:2312.04450} \\
$\sigma_{t\bar tW}$ [pb] & $0.745 \pm 0.055$~\cite{Buonocore:2306.16311} & $0.873 \pm 0.050$~\cite{CMS:2208.06485,ATLAS:2401.05299} \\
$\sigma_{t\bar t\gamma}$ [pb] & $0.296 \pm 0.030$~\cite{ATLAS:2403.09452} & $0.319 \pm 0.015$~\cite{ATLAS:2403.09452} \\
$\sigma_{tj}$ [pb] & $214.2 \pm 3.5$~\cite{Campbell:2020fhf,ATLAS:2403.02126} & $219 \pm 12$~\cite{CMS:2018lgn,ATLAS:2403.02126} \\
$\sigma_{tW}$ [pb] & $79.5^{+2.8}_{-2.3}$~\cite{Kidonakis:2102.11300} & $78 \pm 7$~\cite{CMS:2022ytw,ATLAS:2407.15594} \\
\hline\hline
\end{tabular}
\caption{SM predictions and measurements of the observables entering our analysis. For $F_0$, $F_L$, $\sigma_{t\bar tZ}$, $\sigma_{t\bar tW}$, $\sigma_{tj}$ and $\sigma_{tW}$ we give the weighted average of the two measurements cited, neglecting correlations between them. The averaged $F_0$ and $F_L$ values have a correlation coefficient of $-0.70$. The $t\bar t\gamma$ cross section refers to the fiducial phase space of~\cite{ATLAS:2403.09452}, and the SM prediction for $\sigma_{tj}$ is the NNLO~QCD result quoted in~\cite{ATLAS:2403.02126}.}
\label{tab:inputs}
\end{table}

\begin{table}[t!]
\centering
\small
\renewcommand{\arraystretch}{1.25}
\begin{tabular}{lccc}
\hline\hline
Observable & All four Wilson coefficients & $C_{tW} = C_{tB} = 0$ & Experiment \\
\hline
\multicolumn{4}{l}{\textit{Top-quark decay}} \\
$\Gamma_t$ & $[-1.7, 5.8]$ & $[-0.5, 2.2]$ & $12$ \\
$F_0$ & $[-2.5, 1.2]$ & $0$ & $1.3$ \\
$F_L$ & $[-2.6, 5.4]$ & $0$ & $2.2$ \\
\hline
\multicolumn{4}{l}{\textit{EWPOs}} \\
$m_W$ & $[-0.010, 0.034]$ & $[-0.009, 0.030]$ & $0.010$ \\
$s^2_{\rm eff}$ & $[-0.13, 0.14]$ & $[-0.059, 0.017]$ & $0.069$ \\
$\Gamma_Z$ & $[-0.027, 0.13]$ & $[-0.009, 0.086]$ & $0.092$ \\
$R_b$ & $[-0.08, 0.25]$ & $[-0.06, 0.24]$ & $0.31$ \\
$A_b$ & $[-0.020, 0.033]$ & $[-0.003, 0.026]$ & $2.2$ \\
\hline
\multicolumn{4}{l}{\textit{FCNCs}} \\
${\rm BR}(B \to X_s \gamma)$ & $[-12, 5.9]$ & $[-2.7, 0.6]$ & $5.4$ \\
${\rm BR}(B_s \to \mu^+ \mu^-)$ & $[-22, 7.1]$ & $[-21, 5.3]$ & $8.1$ \\
${\rm BR}(K^+ \to \pi^+ \nu \bar \nu)$ & $[-9.9, 3.2]$ & $[-9.6, 2.4]$ & $19$ \\
${\rm BR}(K_L \to \pi^0 \nu \bar \nu)$ & $[-14, 4.6]$ & $[-14, 3.4]$ & -- \\
\hline
\multicolumn{4}{l}{\textit{Top-quark production at $\sqrt{s} = 13 \, {\rm TeV}$}} \\
$\sigma_{t\bar tZ}$ & $[-1.1, 2.4]$ & $[-0.7, 2.3]$ & $5.6$ \\
$\sigma_{t\bar tW}$ & $[-0.12, 0.59]$ & $[-0.009, 0.041]$ & $5.7$ \\
$\sigma_{t\bar t\gamma}$ & $[-0.23, 0.69]$ & $[-0.008, 0.033]$ & $4.7$ \\
$\sigma_{tj}$ & $[-0.5, 2.8]$ & $[-0.5, 2.2]$ & $5.5$ \\
$\sigma_{tW}$ & $[-1.9, 2.5]$ & $[-0.5, 2.2]$ & $9.0$ \\
\hline\hline
\end{tabular}
\caption{Maximal deviations $\Delta O/O_{\rm SM}$ in \% from the SM predictions allowed at 95\%~CL by our fit, i.e.~for $\chi^2 \leq \chi^2_{\rm min} + 3.84$, assuming $\Lambda = 1 \, {\rm TeV}$. In the second column all four Wilson coefficients are varied, while in the third column $C_{tW} = C_{tB} = 0$. The last column gives the relative experimental uncertainty of the measurements listed in~Table~\ref{tab:inputs}. The decay $K_L \to \pi^0 \nu \bar \nu$ is not included in the~fit, so the corresponding entries are predictions.}
\label{tab:maxdev}
\end{table}

The maximal deviations from the SM predictions compatible with our fit at 95\%~CL are given in~Table~\ref{tab:maxdev}. The largest effects are possible in the rare decays $B_s \to \mu^+ \mu^-$, $K^+ \to \pi^+ \nu \bar \nu$ and $K_L \to \pi^0 \nu \bar \nu$, whose branching ratios can be suppressed by up to about 20\%, 10\% and 15\%, respectively, making improved measurements of these modes promising probes of the scenario considered here. Only in the presence of dipole operators can the branching ratio of $B \to X_s \gamma$ be lowered by up to about 12\%, and $\Gamma_t$ and $F_L$ be enhanced by up to about 6\% and 5\%, respectively. The effects in $t\bar tZ$ and single-top production are limited to a few percent, and those in $t\bar tW$ and $t\bar t\gamma$ to below~1\%. For larger~$\Lambda$, the possible deviations in the top-quark observables decrease further, because the loop-induced effects in the EWPOs and FCNCs grow logarithmically relative to the tree-level effects. For~$\Lambda = 3 \, {\rm TeV}$, the maximal enhancements of~$\Gamma_t$, $\sigma_{t\bar tZ}$, $\sigma_{tj}$ and $\sigma_{tW}$ amount to 4.1\%, 1.5\%, 1.8\% and 1.7\%, respectively. The same holds for $F_0$ and $F_L$, whose maximal shifts drop to $-1.8\%$ and~$+3.9\%$, since the $B \to X_s \gamma$ constraint on the dipole operators strengthens logarithmically with $\Lambda$. The~deviations in the EWPOs and in the rare decays, on the other hand, are limited directly by the corresponding measurements and are essentially independent~of~$\Lambda$.

Our results rely on the boundary condition~\eqref{eq:BCexample} and the operator set~\eqref{eq:basisMI}, i.e.~on the absence of $Q_{HD}$ and~$Q_{HWB}$ at the scale~$\Lambda$, and of semileptonic operators that could compensate the shifts in the rare decays. The~relation $C_{Hq}^{(1)} = -C_{Hq}^{(3)}$ and, at tree~level, the absence of~$Q_{HD}$ can be enforced by custodial symmetry~\cite{Agashe:2006at,Agashe:2004rs}, whereas custodial symmetry does not forbid~$Q_{HWB}$. Relaxing these assumptions opens up approximately flat directions. In the case of~$\Lambda = 1 \, {\rm TeV}$, a free $C_{HD}(\Lambda)$, which can cancel the RG-induced contribution to~$T$, raises the maximal enhancement of~$\Gamma_t$ from 5.8\% to 6.1\%, and from~2.2\% to~4.1\% for $C_{tW} = C_{tB} = 0$. Dropping $B_s \to \mu^+ \mu^-$ and $K^+ \to \pi^+ \nu \bar \nu$ from the fit, which mimics a cancellation by semileptonic operators, gives 6.9\% and~5.0\%. If $C_{HWB}$ floats as~well, the~top-quark~width can reach~12\%, but only for large Wilson coefficients, tuned cancellations in $S$ and $T$, and an EFT expansion that is no longer under control. Our bounds thus hold in the absence of tuned cancellations with operators not included in~\eqref{eq:basisMI}. In~the~CH~models of~Section~\ref{sec:modeldependent}, the sign of~$C_{HWB}$ and the size of~$C_{HD}$ are fixed by the power counting, which allows such cancellations only in part. Finally, if the~$b \to s$ dipole operators vanish at~$\mu_t$ instead of~$\Lambda$, the~$B \to X_s \gamma$ constraint weakens and $\Gamma_t$ can be enhanced by up to 7.5\%. The pattern is similar for~$\Lambda = 3 \, {\rm TeV}$.

\section{Model-dependent analysis}
\label{sec:modeldependent}

Section~\ref{sec:modelindependent} showed that the existing constraints allow deviations in the top-quark width of up to about 6\% with large dipole contributions, but only of about~2\% with current operators~alone. We now ask whether CH~models~\cite{Agashe:2004rs,Agashe:2005dk,Contino:2006nn,Panico:2015jxa} can realise such effects.

In CH~models, the size of the Wilson coefficients~\eqref{eq:parametersMI} can be estimated with the SILH power counting~\cite{Giudice:2007fh}, in which the new dynamics is characterised by a single coupling~$g_\ast$ and a single mass~scale
\beq
m_\ast = g_\ast f \,,
\label{eq:mstar}
\eeq
where $f$ is the decay constant of the strong sector, in which the Higgs arises as a pseudo-Nambu-Goldstone boson. We identify $\Lambda = m_\ast$. With partial compositeness~\cite{Kaplan:1991dc}, $q_3$ and $u_3$ mix linearly with operators of the strong sector. The mixing parameters $\epsilon_q$ and $\epsilon_u$ measure their degree of compositeness and generate the top-quark Yukawa coupling
\beq
y_t \sim g_\ast \hspace{0.25mm} \epsilon_q \hspace{0.25mm} \epsilon_u \,.
\label{eq:partialcomposite}
\eeq

In terms of these parameters, the Wilson coefficients of the current operators scale as~\cite{Giudice:2007fh,Contino:2010rs,Panico:2015jxa}
\beq
C_q \sim g_\ast^2 \hspace{0.25mm} \epsilon_q^2 \sim \frac{y_t^2}{\epsilon_u^2} \,, \qquad C_u \sim g_\ast^2 \hspace{0.25mm} \epsilon_u^2 \sim \frac{y_t^2}{\epsilon_q^2} \,,
\label{eq:SILHcurrents}
\eeq
where we have used~\eqref{eq:Zbbcus}, which follows from a custodial symmetry of the strong sector~\cite{Agashe:2006at}. Since $C_q \hspace{0.25mm} C_u \sim g_\ast^2\hspace{0.25mm} y_t^2$, at least one of the two Wilson coefficients is parametrically larger than~$y_t^2$. For a fully composite $u_3$, one has $C_u \sim g_\ast^2$ and $C_q \sim y_t^2$, and vice versa for a fully composite $q_3$. The EW~dipole operators contain the field strengths of the elementary gauge bosons. If these couple minimally to the strong sector, the dipoles arise only at the loop level~\cite{Giudice:2007fh}, as is generically the case in weakly coupled renormalisable extensions of the~SM~\cite{Arzt:1994gp,Einhorn:2013kja}, so that
\beq
C_{tW} \sim \frac{g_\ast^2}{16 \pi^2} \, y_t \hspace{0.25mm} g_L \,, \qquad C_{tB} \sim \frac{g_\ast^2}{16 \pi^2} \, y_t \hspace{0.25mm} g_Y \,.
\label{eq:SILHdipoles}
\eeq
In non-minimally coupled theories, the loop factor is absent, and the Wilson coefficients behave as $C_{tW} \sim y_t\hspace{0.25mm} g_L$ and $C_{tB} \sim y_t\hspace{0.25mm} g_Y$, as also follows from~\eqref{eq:SILHdipoles} for $g_\ast \to 4 \pi$. We consider both cases below.

The strong dynamics also generates $Q_{HWB}$ and $Q_{HD}$ directly at~$m_\ast$. Tree-level exchange of vector resonances gives~\cite{Giudice:2007fh}
\beq
C_{HWB} \sim \frac{g_L \hspace{0.25mm} g_Y}{4} \,,
\label{eq:SILHCHWB}
\eeq
corresponding to a positive contribution $S \sim \left ( 4 \hspace{0.25mm} s_w^2/\alpha \right ) m_W^2/m_\ast^2$. This direct contribution exceeds the RG-induced one, which in minimally coupled theories is a two-loop effect, see~\eqref{eq:SILHdipoles}. Hence $S$ alone requires $m_\ast \gtrsim {\rm few} \, {\rm TeV}$, independently of the top-quark sector. The Wilson coefficient $C_{HD}$ contributes to $T$. It vanishes at tree~level if the strong sector respects the custodial $SO(4) \simeq SU(2)_L \times SU(2)_R$, as in $SO(5)/SO(4)$ models~\cite{Agashe:2004rs} and their holographic duals~\cite{Agashe:2003zs}, and is then induced at one loop by the elementary-composite mixings, which break custodial symmetry. For the mixing of~$q_3$ one estimates~\cite{Panico:2015jxa}
\beq
C_{HD} \sim \frac{N_c}{16 \pi^2} \, g_\ast^4 \hspace{0.25mm} \epsilon_q^4 \sim \frac{N_c}{16 \pi^2} \, C_q^2 \,,
\label{eq:SILHCHD}
\eeq
where $N_c = 3$ is the number of colours and the sign is model dependent. For $C_q \sim y_t^2$, this top-partner threshold correction is subleading to the logarithmically enhanced RG-induced contribution~\eqref{eq:LLexample}, while for a strongly composite $q_3$, i.e.~$C_q \gg y_t^2$, it is comparable or even~larger.

The matching at~$m_\ast$ in CH~models generically induces sizeable contributions to further operators~\cite{Haisch:2026eyq}. In particular, third-generation four-quark operators are generated at tree~level and affect the EWPOs at the loop level~\cite{Haisch:2026eyq,Allwicher:2023aql,Allwicher:2023shc,Stefanek:2024kds,Haisch:2024wnw,DiNoi:2025uhu}. Since they enter neither the $t \to bW$ decay~\cite{Boughezal:2019xpp,Haisch:2024wnw} nor the other top-quark observables considered here at tree~level, we do not include them. Barring accidental cancellations, they, like the operators that modify the Higgs-boson couplings and are constrained by Higgs measurements, can only tighten the constraints, so the maximal deviations derived below should be read as upper bounds.

For the numerical analysis, we turn the estimates~\eqref{eq:SILHcurrents} to~\eqref{eq:SILHCHD} into the parametrisation
\beq \label{eq:CHscan}
\begin{aligned}
C_q & = c_q \hspace{0.25mm} g_\ast^2 \hspace{0.25mm} \epsilon_q^2 \,, & C_u & = c_u \hspace{0.25mm} g_\ast^2 \hspace{0.25mm} \epsilon_u^2 \,, \\[1mm]
C_{tW} & = c_{tW} \hspace{0.5mm} \frac{g_\ast^2}{16 \pi^2} \hspace{0.5mm} y_t \hspace{0.25mm} g_L \,, & C_{tB} & = c_{tB} \hspace{0.5mm} \frac{g_\ast^2}{16 \pi^2} \hspace{0.5mm} y_t \hspace{0.25mm} g_Y \,, \\[1mm]
C_{HWB} & = c_{HWB} \hspace{0.5mm} \frac{g_L \hspace{0.25mm} g_Y}{4} \,, & C_{HD} & = c_{HD} \hspace{0.5mm} \frac{N_c}{16 \pi^2} \hspace{0.5mm} g_\ast^4 \hspace{0.25mm} \epsilon_q^4 \,,
\end{aligned}
\eeq
where $y_t = g_\ast \hspace{0.25mm} \epsilon_q \hspace{0.25mm} \epsilon_u$. The unknown ${\cal O}(1)$ factors $c_i$ with $i = q, u, tW, tB, HWB, HD$ are varied in the ranges $|c_i| \in [1/3, 3]$ with free signs, except for~$c_{HWB} > 0$, since vector resonances contribute positively to $S$. For~non-minimally coupled theories, we replace $g_\ast^2/(16 \pi^2) \to 1$ in $C_{tW}$ and~$C_{tB}$. We~consider three benchmark scenarios, a fully composite~$u_3$~($\epsilon_u = 1$, $\epsilon_q = y_t/g_\ast$), a fully composite~$q_3$~($\epsilon_q = 1$, $\epsilon_u = y_t/g_\ast$) and equal compositeness~$\big($$\epsilon_q = \epsilon_u = (y_t/g_\ast)^{1/2}$$\big)$, with $g_\ast \in [1, 4 \pi]$. Each parameter point is evolved from $m_\ast$ to the low scales with the complete one-loop~RGEs and confronted with the data through the~$\chi^2$~function~\eqref{eq:chi2}. As for Table~\ref{tab:maxdev}, a point is allowed if $\chi^2 \leq \chi^2_{\rm min} + 3.84$, with~$\chi^2_{\rm min}$~the minimum within the considered scenario. The~maximal deviations are obtained from a random scan of the $c_i$ combined with a constrained optimisation.

\begin{figure}[t!]
\begin{center}
\includegraphics[width=\textwidth]{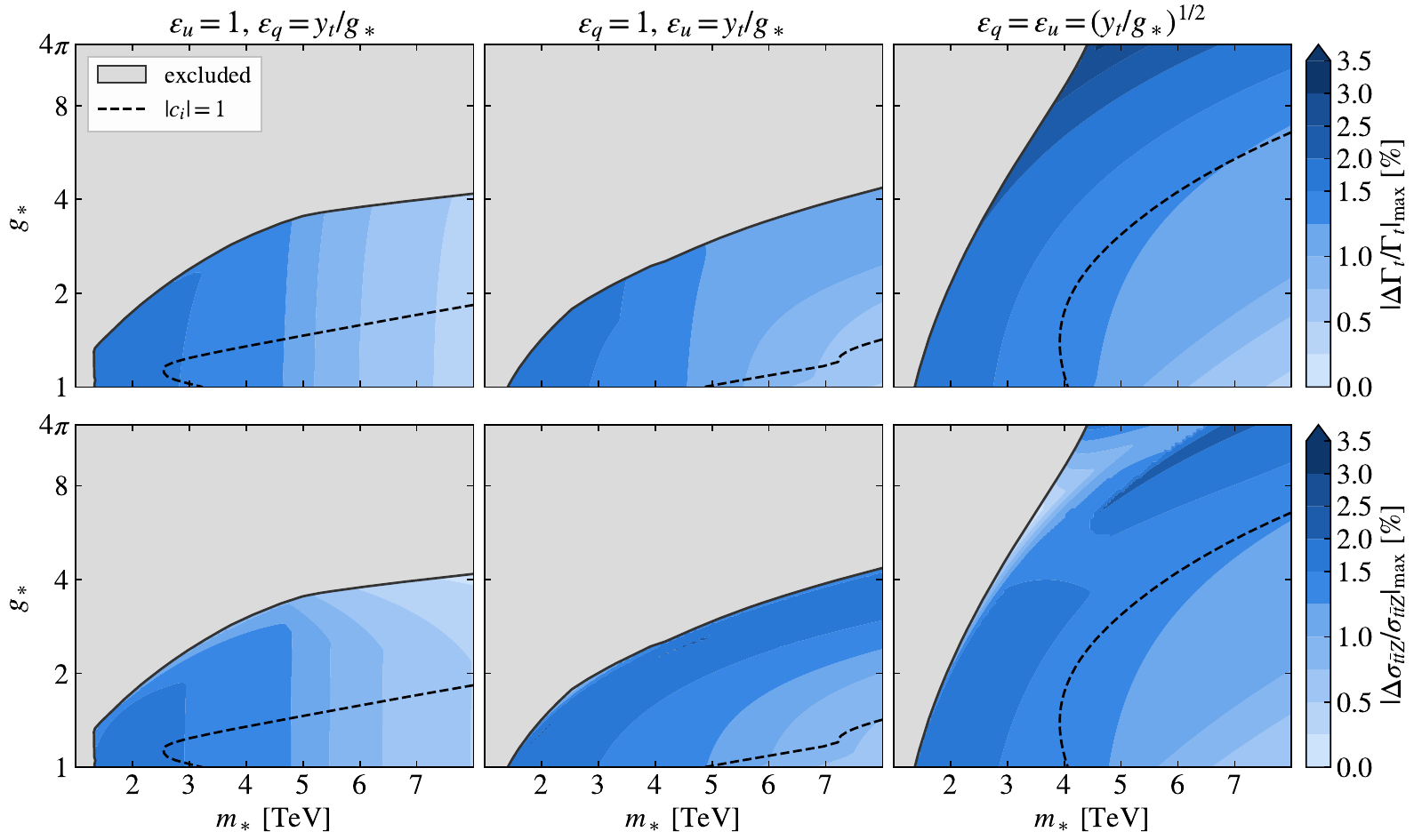}
\end{center}
\vspace{-4mm}
\caption{\label{fig:CHplane} Maximal relative deviations of the top-quark width (upper row) and of the $t \bar t Z$ cross section (lower row) in the $m_\ast$--$g_\ast$ plane for a composite $u_3$ (left), a composite $q_3$ (middle) and equal compositeness (right), assuming minimally coupled dipole operators. At each point, the deviations are maximised over $|c_i| \in [1/3, 3]$ subject to $\chi^2 \leq \chi^2_{\rm min} + 3.84$. The grey regions are excluded for all $c_i$, while the dashed curves bound the region allowed for $|c_i| = 1$.}
\end{figure}

\begin{table}[t!]
\centering
\small
\renewcommand{\arraystretch}{1.25}
\begin{tabular}{cccccccccc}
\hline\hline
 & \multicolumn{4}{c}{Minimal coupling} & & \multicolumn{4}{c}{Non-minimal coupling} \\
\cline{2-5} \cline{7-10}
$m_\ast$ [TeV] & $\Gamma_t$ & $F_L$ & $\sigma_{t\bar tZ}$ & $\sigma_{tj}$ & & $\Gamma_t$ & $F_L$ & $\sigma_{t\bar tZ}$ & $\sigma_{tj}$ \\
\hline
\multicolumn{10}{l}{\textit{Composite $u_3$ ($\epsilon_u = 1$, $\epsilon_q = y_t/g_\ast$)}} \\
2 & $1.8$ & $0.15$ & $1.7$ & $1.7$ & & $4.3$ & $3.9$ & $1.8$ & $2.0$ \\
3 & $1.5$ & $0.12$ & $1.5$ & $1.5$ & & $3.9$ & $3.4$ & $1.5$ & $1.8$ \\
4 & $1.4$ & $0.11$ & $1.3$ & $1.3$ & & $2.9$ & $1.9$ & $1.3$ & $1.6$ \\
6 & $0.81$ & $0.07$ & $0.85$ & $0.76$ & & $1.5$ & $0.81$ & $1.0$ & $0.92$ \\
\hline
\multicolumn{10}{l}{\textit{Composite $q_3$ ($\epsilon_q = 1$, $\epsilon_u = y_t/g_\ast$)}} \\
2 & $1.9$ & $0.10$ & $2.0$ & $1.8$ & & $4.3$ & $3.8$ & $2.0$ & $2.1$ \\
3 & $1.6$ & $0.09$ & $1.9$ & $1.6$ & & $4.0$ & $3.4$ & $1.8$ & $1.9$ \\
4 & $1.4$ & $0.07$ & $2.0$ & $1.3$ & & $2.9$ & $1.9$ & $2.0$ & $1.6$ \\
6 & $1.2$ & $0.06$ & $1.8$ & $1.1$ & & $1.8$ & $0.81$ & $1.8$ & $1.3$ \\
\hline
\multicolumn{10}{l}{\textit{Equal compositeness ($\epsilon_q = \epsilon_u = (y_t/g_\ast)^{1/2}$)}} \\
2 & $2.0$ & $0.22$ & $1.9$ & $1.8$ & & $4.3$ & $3.8$ & $1.9$ & $2.1$ \\
3 & $2.1$ & $0.48$ & $1.7$ & $1.8$ & & $4.0$ & $3.4$ & $1.7$ & $2.0$ \\
4 & $2.6$ & $0.94$ & $1.5$ & $2.0$ & & $3.2$ & $1.9$ & $1.5$ & $2.0$ \\
6 & $2.3$ & $0.81$ & $2.1$ & $1.7$ & & $2.3$ & $0.81$ & $2.1$ & $1.7$ \\
\hline\hline
\end{tabular}
\caption{Maximal deviations $|\Delta O/O_{\rm SM}|$ in \% from the SM predictions allowed at 95\%~CL in the three CH benchmark scenarios, maximised over $g_\ast \in [1, 4 \pi]$ and $|c_i| \in [1/3, 3]$. In the left block the dipole operators are loop suppressed (minimal coupling), while in the right block they are unsuppressed (non-minimal coupling).}
\label{tab:CHmaxdev}
\end{table}
 
Figure~\ref{fig:CHplane} shows the results for minimally coupled dipoles. For a composite~$u_3$, $C_u \propto g_\ast^2$ grows quickly with the strong coupling and, through its $y_t$-enhanced mixing into $C_{HD}$, see~\eqref{eq:LLexample}, generates a sizeable contribution to $T$, constrained mainly by $m_W$. We find $g_\ast \lesssim 2.4$ for $m_\ast = 3 \, {\rm TeV}$ and still $g_\ast \lesssim 4.2$ for $m_\ast = 8 \, {\rm TeV}$. For a composite $q_3$, $C_q \propto g_\ast^2$, and the threshold correction $C_{HD} \propto g_\ast^4$ of~\eqref{eq:SILHCHD} is not suppressed by~$\epsilon_q$, so that $g_\ast \lesssim 2.0$ ($g_\ast \lesssim 4.4$) for $m_\ast = 3 \, {\rm TeV}$~($m_\ast = 8 \, {\rm TeV}$). For equal compositeness,~$C_q$ and $C_u$ grow only linearly with~$g_\ast$, and $g_\ast = 4 \pi$ is allowed for $m_\ast \gtrsim 4.4 \, {\rm TeV}$. Masses as low as $1.3 \, {\rm TeV}$ to $1.4 \, {\rm TeV}$ remain viable in all three scenarios, but only for special choices of the~$c_i$ that cancel the direct against the RG-induced contributions to $S$ and $T$. For~$|c_i| = 1$, one instead needs $m_\ast \gtrsim 2.5 \, {\rm TeV}$, $4.9 \, {\rm TeV}$ and $3.9 \, {\rm TeV}$, respectively, in line with the estimate from~$S$.

Within the allowed regions, $\Gamma_t$ deviates by at most $2\%$ from its~SM value for a composite~$u_3$ or $q_3$, with the largest effects at the smallest allowed~$m_\ast$. Since $g_\ast$ is bounded in these two scenarios, the dipole Wilson coefficients are strongly suppressed, and the shift stems from $C_{Hq}^{(3)} = -C_q$, in line with the maximum of about 2\% found for current~operators~alone. For equal compositeness, the larger allowed values of $g_\ast$ let $C_{HD}$ and the dipole Wilson coefficients compensate the indirect constraints on $C_q$, and $|\Delta \Gamma_t/\Gamma_t|$ reaches $3.1\%$ for $m_\ast \simeq 4.6 \, {\rm TeV}$ and $g_\ast$ close to~$4 \pi$. Since large $g_\ast$ also lifts the loop suppression of the dipole operators, $F_L$ is shifted by up to about $1\%$, compared to at most $0.2\%$ in the other two scenarios. The $t \bar t Z$~cross section, which depends on $C_q$ and $C_u$ at tree~level, deviates by at most about $2\%$ in all three scenarios, close to the model-independent maximum for $C_{tW} = C_{tB} = 0$ in~Table~\ref{tab:maxdev}. In the region allowed for $|c_i| = 1$, the deviations in $\Gamma_t$ and $\sigma_{t \bar t Z}$ do not exceed~$1.6\%$.

Table~\ref{tab:CHmaxdev} collects the maximal deviations for $m_\ast = 2 \, {\rm TeV}$, $3 \, {\rm TeV}$, $4 \, {\rm TeV}$ and $6 \, {\rm TeV}$. For~minimally coupled dipoles, all four observables deviate by at most about $3\%$, and~$F_L$~by at most about $1\%$. Without loop suppression, $C_{tW} \sim y_t \hspace{0.25mm} g_L$, and the maximal deviations in~$\Gamma_t$ and~$F_L$ grow to about $4\%$ for $m_\ast = 2 \, {\rm TeV}$ and to about $3\%$ and $2\%$ for $m_\ast = 4 \, {\rm TeV}$, largely independently of the scenario. Those in $t \bar t Z$ and single-top production increase by at most one percentage point. These maxima require correlated choices of the coefficients~$c_i$: for~$m_\ast = 2 \, {\rm TeV}$, less than $10^{-3}$ of randomly chosen $c_i$ survive the constraints. For generic~$c_i$ the effects are smaller. With minimally coupled dipoles, 95\% of the randomly sampled allowed points give $|\Delta \Gamma_t/\Gamma_t| < 1.3\%$ for $m_\ast = 3 \, {\rm TeV}$ and $|\Delta \Gamma_t/\Gamma_t| < 1\%$ for $m_\ast = 5 \, {\rm TeV}$.

Overall, in CH~models with SILH power counting, EWPOs and FCNCs limit the deviations in the top-quark observables to a few percent, typically about~$1\%$. The deviations of about 6\% in $\Gamma_t$ allowed model-independently require large dipoles, which minimally coupled~CH~models cannot generate, and even non-minimally coupled theories with $m_\ast \simeq 2 \, {\rm TeV}$ reach only about~4\%. Apart from $F_L$ in non-minimally coupled theories with $m_\ast \lesssim 3 \, {\rm TeV}$, all deviations lie below the current experimental uncertainties in~Table~\ref{tab:inputs}.

\section{Conclusions}
\label{sec:conclusions}

Apart from the Higgs boson, whose width is accessible only indirectly, the top quark has by far the least precisely known width of the four heaviest SM particles: $\Gamma_t$ is currently known only to about 10\% to~15\%. This raises the question of how much room is left for BSM physics to modify it. We~have addressed this question in the SMEFT, considering the operators that change the EW couplings of the top quark at tree~level. We imposed~the custodial relation~\eqref{eq:Zbbcus} at the BSM scale and evolved the Wilson coefficients down to the EW scale with the complete one-loop~RGEs. The resulting global analysis combines top-quark decay and production with EWPOs and FCNCs, and the pocket formulae given in~Section~\ref{sec:pocket} make it easy to see which observable drives which constraint.

The main lesson is that the strongest constraints do not come from top-quark measurements at all. The relation~\eqref{eq:Zbbcus} protects the $Z b_L \bar b_L$ coupling at tree~level, but this protection does not survive RG evolution. Loop effects enhanced by the top-quark Yukawa coupling feed into the $T$ parameter and into flavour-changing $Z$ couplings, so that $m_W$ and $B_s \to \mu^+ \mu^-$ end up limiting the current operators more tightly than any direct top-quark~observable. In the same way, the EW dipole operators of the top quark mix into $b \to s$ dipole operators, which makes $B \to X_s \gamma$ a strong constraint on~$C_{tW}$ and~$C_{tB}$. Once~all constraints are imposed, and barring tuned cancellations with operators not considered here, $\Gamma_t$ can deviate from its SM value by at most about~6\%, and only if sizeable EW~dipole operators are present. With~current~operators~alone, the effect stays at roughly~2\%. Deviations in $t \bar t Z$ and single-top production are limited to a few percent, whereas the branching ratios of $B_s \to \mu^+ \mu^-$, $K^+ \to \pi^+ \nu \bar \nu$, $K_L \to \pi^0 \nu \bar \nu$ and $B \to X_s \gamma$ could still be suppressed by up to about 20\%, 10\%, 15\% and 12\%, respectively.

Explicit models tend to fall short of these maximal effects. In CH~models with SILH power counting and partial compositeness, the dipole operators arise only at the loop level if the elementary gauge bosons couple minimally to the strong sector~\cite{Giudice:2007fh}. The top-quark width then changes by at most about 3\%, and typically by about 1\%. Only~non-minimally coupled theories with resonances as light as about $2 \, {\rm TeV}$ get close to the model-independent maximum, with shifts of up to around 4\%. Since the EW~dipole operators are generically loop suppressed in weakly coupled renormalisable extensions of the SM~\cite{Arzt:1994gp,Einhorn:2013kja}, we believe that this conclusion is fairly model independent: in most models with heavy new particles, it should be difficult to push $\Gamma_t$ beyond 2\% to 3\%. Modifications of a similar size can also arise if the top quark has an additional decay mode into a new light~scalar~\cite{Dobrescu:2026ivw}.

Seeing such effects directly would require measuring~the top-quark width at the percent level, which is out of reach at the LHC. Even under optimistic assumptions, the high-luminosity LHC~(HL-LHC) is projected to reach a precision of about 5\%~\cite{Schwienhorst:2022yqu}, while extractions from resonant and non-resonant $WbWb$ production achieve only about 20\%~\cite{Herwig:2019obz,Baskakov:2018huw}. This would change at the electron-positron Future Circular Collider (FCC-ee)~\cite{FCC:2018evy,FCC:2025lpp}, where a threshold scan is expected to determine~$\Gamma_t$ with an experimental uncertainty below 1\% and a theoretical uncertainty of about 2\%~\cite{Defranchis:2025auz}. Deviations of several percent, as possible with sizeable dipole operators, would then become testable, whereas the 1\% effects typical of CH~models would remain below the theoretical uncertainty. Indirect probes alone cannot close this window. Using the projected precision of the $Z$-pole measurements at FCC-ee~\cite{Greljo:2025ggc}, we find that EWPOs would restrict the effects of current operators on~$\Gamma_t$ to below 0.1\%. The dipole operators, however, enter the EWPOs only through the combination that contributes to the $S$~parameter. The orthogonal direction is constrained by the $W$-boson helicity fractions, so that even with the precision expected at the HL-LHC~\cite{Azzi:2019yne,Schwienhorst:2022yqu}, the top-quark width could still deviate by about~2\%.

We close with a remark on $t \bar t W$ production at the LHC. A recent CMS measurement at $\sqrt{s} = 13.6 \, {\rm TeV}$~\cite{CMS:2026alc} lies about 30\% above the latest SM prediction~\cite{Kidonakis:2023jpj}, continuing the upward trend of the $13 \, {\rm TeV}$ data in~Table~\ref{tab:inputs}. The operators studied here shift $\sigma_{t \bar t W}$ by less than 1\%, so if the excess is confirmed, its origin would have to lie elsewhere, for instance in missing higher-order corrections or in four-quark operators with light quarks. Either way, it would not change our conclusions about the top-quark width.

\acknowledgments
I thank Bogdan Dobrescu for an entertaining talk at TOP2026~\cite{Dobrescu:TOP2026} on the results of~\cite{Dobrescu:2026ivw}, which made me realise how poorly the top-quark width is actually known. I am grateful to Michelangelo Mangano for asking how large new-physics effects on the top-quark width can be without committing to a specific model, the question that started this project. I also thank him for his careful reading of the manuscript and his insightful comments, which improved the final version. I also thank Didar Dobur and Ma{\l}gorzata Worek for inviting me to TOP2026, and the workshop participants, in particular Giuseppe~Bevilacqua, Luca Buonocore, Michael Czakon, Stefano~Di~Noi, Gauthier~Durieux, Oleksii Matsedonskyi, Joshua McFayden and Ken Mimasu, for interesting discussions. Thanks also go to the team of Belek Rent A Bike \& Scooter for a brilliant ride, which turned a great workshop into a fantastic one. I used Claude~Haiku~4.5 and Opus~5.5~(Anthropic) to help with various aspects of this~work. I~reviewed and edited all content produced with their help and take full responsibility for the results~presented.

\appendix

\section{Constraints from top-quark observables alone}
\label{app:toponly}

\begin{figure}[t!]
\centering
\includegraphics[width=\textwidth]{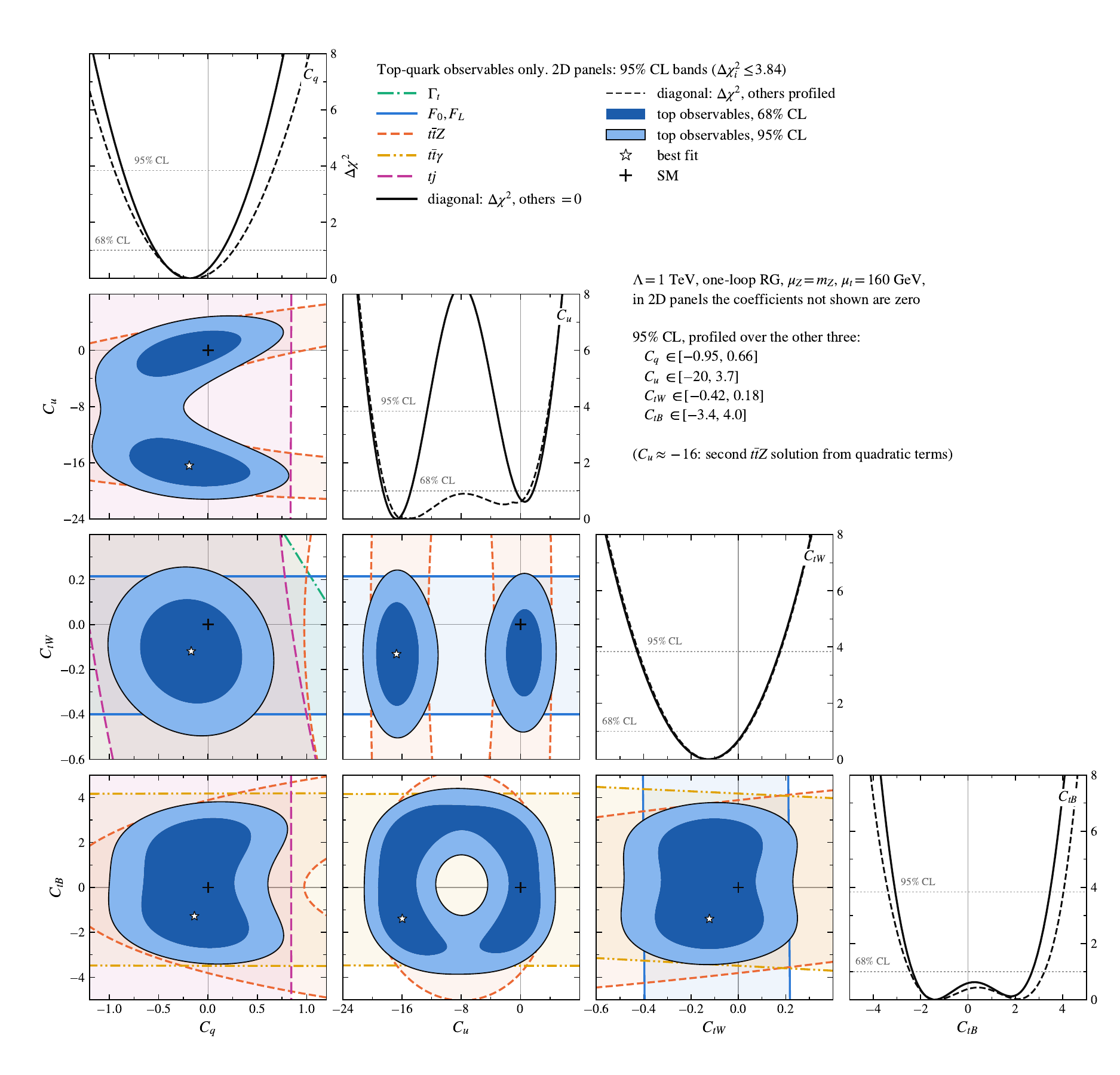}
\vspace{-8mm}
\caption{As Figure~\ref{fig:triangle}, but including only the top-quark decay and production observables. The~coloured bands in the off-diagonal panels show the 95\%~CL region $\Delta \chi^2_i \leq 3.84$ of every observable that constrains the plane: $\Gamma_t$ (dash-dotted green), $F_0$ and $F_L$ (solid blue), $\sigma_{t\bar tZ}$ (dashed orange), $\sigma_{t\bar t\gamma}$ (dash-dot-dotted yellow) and $\sigma_{tj}$ (long-dashed magenta). The dark and light blue areas are the 68\%~CL and 95\%~CL regions of the top-only fit, $\Delta \chi^2 \leq 2.30$ and $\Delta \chi^2 \leq 5.99$. Note~the different axis ranges compared to Figure~\ref{fig:triangle}.}
\label{fig:triangletop}
\end{figure}

To better see how much the indirect constraints matter, we repeat the global fit of~Section~\ref{sec:numerics} using only the top-quark measurements of~Table~\ref{tab:inputs}, i.e.~$\Gamma_t$, $F_0$, $F_L$ and the five production cross sections. Everything else is unchanged: $\Lambda = 1 \, {\rm TeV}$, one-loop RG evolution, NLO~QCD normalisation where available, and terms quadratic in the Wilson coefficients for the production cross sections. The results are shown in~Figure~\ref{fig:triangletop}.

The SM gives $\chi^2_{\rm SM} = 6.0$ for these observables, and the best fit lowers this to $\chi^2_{\rm min} = 4.1$, which is not significant. About half of $\chi^2_{\rm SM}$ comes from $\sigma_{t\bar tW}$, which none of the four Wilson~coefficients can shift appreciably. Profiling over the remaining Wilson coefficients, we find the 95\%~CL intervals
\beq
\begin{gathered}
C_q \in [-0.95, 0.66] \,, \qquad C_u \in [-20, 3.7] \,, \\[2mm]
C_{tW} \in [-0.42, 0.18] \,, \qquad C_{tB} \in [-3.4, 4.0] \,.
\end{gathered}
\label{eq:intervalstop}
\eeq
Only the bound on $C_{tW}$ is similar to that in the global fit~\eqref{eq:intervals95}, since in both cases it is set mainly by the $W$-boson helicity fractions, while in the global fit $m_W$ and $B \to X_s \gamma$ together tighten it by about 25\%. The intervals for $C_q$ and $C_{tB}$ are about six and thirteen times wider. Here $C_q$ is constrained mainly by $t$-channel single-top production and more weakly by~$\Gamma_t$, and $C_{tB}$ by $t\bar t\gamma$ and $t\bar tZ$. The cross sections $\sigma_{t\bar tW}$ and $\sigma_{tW}$ do not cut into any of the planes shown.

The Wilson coefficient $C_u$ is probed only by $t\bar tZ$ production, and here the quadratic terms matter. For $C_u \simeq -16$, the interference and the squared dimension-six term each change $\sigma_{t\bar tZ}$ by almost 90\%, but with opposite signs, so that they cancel. This gives a second minimum that fits the data slightly better than the one near the SM. It is not~physical: the~EFT~expansion in $1/\Lambda^2$ is clearly not under control there, and the RG-induced contribution to the Peskin-Takeuchi~$T$ parameter, see~\eqref{eq:dgLbTnumbers}, excludes it by a wide margin. This second solution explains the ring-shaped regions in the panels involving~$C_u$ and the long tail of the~$C_u$ interval in~\eqref{eq:intervalstop}.

With top-quark data alone, the top-quark width can deviate from its SM prediction by between about $-5\%$ and $+13\%$, and $\sigma_{tj}$ by up to about $+11\%$, even when $|C_u| \leq 5$ is imposed to remove the unphysical solution. Such deviations are as large as the current experimental uncertainty of~$\Gamma_t$. The loop-induced constraints from EWPOs and FCNCs shrink the allowed range to less than half its size, namely to the $[-1.7, 5.8]\%$ of Table~\ref{tab:maxdev}.


\begin{thebibliography}{100}

\bibitem{ParticleDataGroup:2026aaa}
{\bf Particle Data Group} Collaboration, F.~Takahashi et~al., {\it {Review of
Particle Physics}}, {\em Int. J. Mod. Phys. A} {\bf 41} (2026) 2630011.

\bibitem{ALEPH:2005ab}
{\bf ALEPH, DELPHI, L3, OPAL, SLD, LEP Electroweak Working Group, SLD
Electroweak Group, SLD Heavy Flavour Group} Collaboration, S.~Schael et~al.,
{\it {Precision electroweak measurements on the $Z$ resonance}}, {\em Phys.
Rept.} {\bf 427} (2006) 257--454,
[\href{http://arxiv.org/abs/hep-ex/0509008}{{\tt hep-ex/0509008}}].

\bibitem{ALEPH:2013dgf}
{\bf ALEPH, DELPHI, L3, OPAL, LEP Electroweak} Collaboration, S.~Schael et~al.,
{\it {Electroweak Measurements in Electron-Positron Collisions at
W-Boson-Pair Energies at LEP}}, {\em Phys. Rept.} {\bf 532} (2013) 119--244,
[\href{http://arxiv.org/abs/1302.3415}{{\tt arXiv:1302.3415}}].

\bibitem{CDF:2007ugt}
{\bf CDF} Collaboration, T.~Aaltonen et~al., {\it {First direct measurement of
the $W$ boson width in $p\bar{p}$ collisions at $\sqrt{s}$~=~1.96~TeV}},
{\em Phys. Rev. Lett.} {\bf 100} (2008) 071801,
[\href{http://arxiv.org/abs/0710.4112}{{\tt arXiv:0710.4112}}].

\bibitem{D0:2009vpf}
{\bf D0} Collaboration, V.~M. Abazov et~al., {\it {Direct measurement of the
$W$ boson width}}, {\em Phys. Rev. Lett.} {\bf 103} (2009) 231802,
[\href{http://arxiv.org/abs/0909.4814}{{\tt arXiv:0909.4814}}].

\bibitem{ATLAS:2024erm}
{\bf ATLAS} Collaboration, G.~Aad et~al., {\it {Measurement of the $W$-boson
mass and width with the ATLAS detector using proton-proton collisions at
$\sqrt{s}$~=~7~TeV}}, {\em Eur. Phys. J. C} {\bf 84} (2024) 1309,
[\href{http://arxiv.org/abs/2403.15085}{{\tt arXiv:2403.15085}}].

\bibitem{Kauer:2012hd}
N.~Kauer and G.~Passarino, {\it {Inadequacy of zero-width approximation for a
light Higgs boson signal}}, {\em JHEP} {\bf 08} (2012) 116,
[\href{http://arxiv.org/abs/1206.4803}{{\tt arXiv:1206.4803}}].

\bibitem{Caola:2013yja}
F.~Caola and K.~Melnikov, {\it {Constraining the Higgs boson width with $ZZ$
production at the LHC}}, {\em Phys. Rev. D} {\bf 88} (2013) 054024,
[\href{http://arxiv.org/abs/1307.4935}{{\tt arXiv:1307.4935}}].

\bibitem{CMS:2022ekd}
{\bf CMS} Collaboration, A.~Tumasyan et~al., {\it {Measurement of the Higgs
boson width and evidence of its off-shell contributions to $ZZ$ production}},
 {\em Nature Phys.} {\bf 18} (2022) 1329--1334,
[\href{http://arxiv.org/abs/2202.06923}{{\tt arXiv:2202.06923}}].

\bibitem{ATLAS:2023dnm}
{\bf ATLAS} Collaboration, G.~Aad et~al., {\it {Evidence of off-shell Higgs
boson production from $ZZ$ leptonic decay channels and constraints on its
total width with the ATLAS detector}}, {\em Phys. Lett. B} {\bf 846} (2023)
138223, [\href{http://arxiv.org/abs/2304.01532}{{\tt arXiv:2304.01532}}].

\bibitem{CDF:1995wbb}
{\bf CDF} Collaboration, F.~Abe et~al., {\it {Observation of top quark
production in $\bar{p}p$ collisions}}, {\em Phys. Rev. Lett.} {\bf 74}
(1995) 2626--2631, [\href{http://arxiv.org/abs/hep-ex/9503002}{{\tt
hep-ex/9503002}}].

\bibitem{D0:1995jca}
{\bf D0} Collaboration, S.~Abachi et~al., {\it {Observation of the top quark}},
 {\em Phys. Rev. Lett.} {\bf 74} (1995) 2632--2637,
[\href{http://arxiv.org/abs/hep-ex/9503003}{{\tt hep-ex/9503003}}].

\bibitem{ATLAS:2022aof}
{\bf ATLAS, CMS} Collaboration, G.~Aad et~al., {\it {Combination of inclusive
top-quark pair production cross-section measurements using ATLAS and CMS data
at $\sqrt{s}$~=~7~and~8~TeV}}, {\em JHEP} {\bf 07} (2023) 213,
[\href{http://arxiv.org/abs/2205.13830}{{\tt arXiv:2205.13830}}].

\bibitem{CDF:2013fsj}
{\bf CDF} Collaboration, T.~Aaltonen et~al., {\it {Direct Measurement of the
Total Decay Width of the Top Quark}}, {\em Phys. Rev. Lett.} {\bf 111}
(2013) 202001, [\href{http://arxiv.org/abs/1308.4050}{{\tt
arXiv:1308.4050}}].

\bibitem{ATLAS:2017vgz}
{\bf ATLAS} Collaboration, M.~Aaboud et~al., {\it {Direct top-quark decay width
measurement in the $t\bar{t}$ lepton+jets channel at $\sqrt{s}$~=~8~TeV with
the ATLAS experiment}}, {\em Eur. Phys. J. C} {\bf 78} (2018) 129,
[\href{http://arxiv.org/abs/1709.04207}{{\tt arXiv:1709.04207}}].

\bibitem{CMS:2016dqs}
{\bf CMS} Collaboration, {\it {Bounding the top quark
width using final states with two charged leptons and two jets at
$\sqrt{s}$~=~13~TeV}}, 
\href{https://cds.cern.ch/record/2218019}{CMS-PAS-TOP-16-019}, CERN, Geneva, 2016.

\bibitem{D0:2012ejw}
{\bf D0} Collaboration, V.~M. Abazov et~al., {\it {An improved determination of
the width of the top quark}}, {\em Phys. Rev. D} {\bf 85} (2012) 091104,
[\href{http://arxiv.org/abs/1201.4156}{{\tt arXiv:1201.4156}}].

\bibitem{CMS:2014mxl}
{\bf CMS} Collaboration, V.~Khachatryan et~al., {\it {Measurement of the ratio
$\mathcal{B}(t \to Wb)/\mathcal{B}(t \to Wq)$ in $pp$ collisions at
$\sqrt{s}$~=~8~TeV}}, {\em Phys. Lett. B} {\bf 736} (2014) 33--57,
[\href{http://arxiv.org/abs/1404.2292}{{\tt arXiv:1404.2292}}].

\bibitem{Baskakov:2018huw}
A.~Baskakov, E.~Boos, and L.~Dudko, {\it {Model independent top quark width
measurement using a combination of resonant and nonresonant cross sections}},
 {\em Phys. Rev. D} {\bf 98} (2018), no.~11 116011,
[\href{http://arxiv.org/abs/1807.11193}{{\tt arXiv:1807.11193}}].

\bibitem{Herwig:2019obz}
C.~Herwig, T.~Je\v{z}o, and B.~Nachman, {\it {Extracting the Top-Quark Width
from Nonresonant Production}}, {\em Phys. Rev. Lett.} {\bf 122} (2019)
231803, [\href{http://arxiv.org/abs/1903.10519}{{\tt arXiv:1903.10519}}].

\bibitem{Dobrescu:2026ivw}
B.~A. Dobrescu, M.~H. Fieg, and A.~Russo, {\it {Minimal cascade decay of the
top quark through a new scalar}},
\href{http://arxiv.org/abs/2610.07136}{{\tt arXiv:2610.07136}}.

\bibitem{Buchmuller:1985jz}
W.~Buchm{\"u}ller and D.~Wyler, {\it {Effective Lagrangian Analysis of New
Interactions and Flavour Conservation}}, {\em Nucl. Phys. B} {\bf 268}
(1986) 621--653.

\bibitem{Grzadkowski:2010es}
B.~Grzadkowski, M.~Iskrzy\'nski, M.~Misiak, and J.~Rosiek, {\it {Dimension-Six
Terms in the Standard Model Lagrangian}}, {\em JHEP} {\bf 10} (2010) 085,
[\href{http://arxiv.org/abs/1008.4884}{{\tt arXiv:1008.4884}}].

\bibitem{Brivio:2017vri}
I.~Brivio and M.~Trott, {\it {The Standard Model as an Effective Field
Theory}}, {\em Phys. Rept.} {\bf 793} (2019) 1--98,
[\href{http://arxiv.org/abs/1706.08945}{{\tt arXiv:1706.08945}}].

\bibitem{Isidori:2023pyp}
G.~Isidori, F.~Wilsch, and D.~Wyler, {\it {The Standard Model effective field
theory at work}}, {\em Rev. Mod. Phys.} {\bf 96} (2024) 015006,
[\href{http://arxiv.org/abs/2303.16922}{{\tt arXiv:2303.16922}}].

\bibitem{Brod:2014hsa}
J.~Brod, A.~Greljo, E.~Stamou, and P.~Uttayarat, {\it {Probing anomalous
$t\bar{t}Z$ interactions with rare meson decays}}, {\em JHEP} {\bf 02}
(2015) 141, [\href{http://arxiv.org/abs/1408.0792}{{\tt arXiv:1408.0792}}].

\bibitem{deBlas:1507.00757}
J.~de~Blas, M.~Chala, and J.~Santiago, {\it {Renormalization Group Constraints
on New Top Interactions from Electroweak Precision Data}}, {\em JHEP} {\bf
09} (2015) 189, [\href{http://arxiv.org/abs/1507.00757}{{\tt
arXiv:1507.00757}}].

\bibitem{Bissmann:1909.13632}
S.~Bi{\ss}mann, J.~Erdmann, C.~Grunwald, G.~Hiller, and K.~Kr{\"o}ninger, {\it
{Constraining top-quark couplings combining top-quark and $B$ decay
observables}}, {\em Eur. Phys. J. C} {\bf 80} (2020) 136,
[\href{http://arxiv.org/abs/1909.13632}{{\tt arXiv:1909.13632}}].

\bibitem{Bissmann:2020mfi}
S.~Bi{\ss}mann, C.~Grunwald, G.~Hiller, and K.~Kr{\"o}ninger, {\it {Top and
Beauty synergies in SMEFT-fits at present and future colliders}}, {\em JHEP}
{\bf 06} (2021) 010, [\href{http://arxiv.org/abs/2012.10456}{{\tt
arXiv:2012.10456}}].

\bibitem{Bruggisser:2021duo}
S.~Bruggisser, R.~Sch{\"a}fer, D.~van Dyk, and S.~Westhoff, {\it {The Flavor of
UV Physics}}, {\em JHEP} {\bf 05} (2021) 257,
[\href{http://arxiv.org/abs/2101.07273}{{\tt arXiv:2101.07273}}].

\bibitem{Bruggisser:2022rhb}
S.~Bruggisser, D.~van Dyk, and S.~Westhoff, {\it {Resolving the flavor
structure in the MFV-SMEFT}}, {\em JHEP} {\bf 02} (2023) 225,
[\href{http://arxiv.org/abs/2212.02532}{{\tt arXiv:2212.02532}}].

\bibitem{Garosi:2310.00047}
F.~Garosi, D.~Marzocca, A.~Rodr{\'\i}guez-S{\'a}nchez, and A.~Stanzione, {\it
{Indirect constraints on top quark operators from a global SMEFT analysis}},
{\em JHEP} {\bf 12} (2023) 129, [\href{http://arxiv.org/abs/2310.00047}{{\tt
arXiv:2310.00047}}].

\bibitem{Allwicher:2023shc}
L.~Allwicher, C.~Cornella, G.~Isidori, and B.~A. Stefanek, {\it {New physics in
the third generation. A comprehensive SMEFT analysis and future prospects}},
{\em JHEP} {\bf 03} (2024) 049, [\href{http://arxiv.org/abs/2311.00020}{{\tt
arXiv:2311.00020}}].

\bibitem{Bartocci:2023nvp}
R.~Bartocci, A.~Biek{\"o}tter, and T.~Hurth, {\it {A global analysis of the
SMEFT under the minimal MFV assumption}}, {\em JHEP} {\bf 05} (2024) 074,
[\href{http://arxiv.org/abs/2311.04963}{{\tt arXiv:2311.04963}}].

\bibitem{deBlas:2025xhe}
J.~de~Blas, A.~Goncalves, V.~Miralles, L.~Reina, L.~Silvestrini, and M.~Valli,
{\it {Constraining new physics effective interactions via a global fit of
electroweak, Drell-Yan, Higgs, top, and flavour observables}}, {\em JHEP}
{\bf 03} (2026) 013, [\href{http://arxiv.org/abs/2507.06191}{{\tt
arXiv:2507.06191}}].

\bibitem{Agashe:2004rs}
K.~Agashe, R.~Contino, and A.~Pomarol, {\it {The Minimal composite Higgs
model}}, {\em Nucl. Phys. B} {\bf 719} (2005) 165--187,
[\href{http://arxiv.org/abs/hep-ph/0412089}{{\tt hep-ph/0412089}}].

\bibitem{Agashe:2005dk}
K.~Agashe and R.~Contino, {\it {The Minimal composite Higgs model and
electroweak precision tests}}, {\em Nucl. Phys. B} {\bf 742} (2006) 59--85,
[\href{http://arxiv.org/abs/hep-ph/0510164}{{\tt hep-ph/0510164}}].

\bibitem{Contino:2006nn}
R.~Contino, T.~Kramer, M.~Son, and R.~Sundrum, {\it {Warped/composite
phenomenology simplified}}, {\em JHEP} {\bf 05} (2007) 074,
[\href{http://arxiv.org/abs/hep-ph/0612180}{{\tt hep-ph/0612180}}].

\bibitem{Panico:2015jxa}
G.~Panico and A.~Wulzer, {\it {The Composite Nambu-Goldstone Higgs}}, {\em
Lect. Notes Phys.} {\bf 913} (2016)
[\href{http://arxiv.org/abs/1506.01961}{{\tt arXiv:1506.01961}}].

\bibitem{Kaplan:1991dc}
D.~B. Kaplan, {\it {Flavor at SSC energies: A New mechanism for dynamically
generated fermion masses}}, {\em Nucl. Phys. B} {\bf 365} (1991) 259--278.

\bibitem{Giudice:2007fh}
G.~F. Giudice, C.~Grojean, A.~Pomarol, and R.~Rattazzi, {\it {The
Strongly-Interacting Light Higgs}}, {\em JHEP} {\bf 06} (2007) 045,
[\href{http://arxiv.org/abs/hep-ph/0703164}{{\tt hep-ph/0703164}}].

\bibitem{Arzt:1994gp}
C.~Arzt, M.~B. Einhorn, and J.~Wudka, {\it {Patterns of deviation from the
standard model}}, {\em Nucl. Phys. B} {\bf 433} (1995) 41--66,
[\href{http://arxiv.org/abs/hep-ph/9405214}{{\tt hep-ph/9405214}}].

\bibitem{Einhorn:2013kja}
M.~B. Einhorn and J.~Wudka, {\it {The Bases of Effective Field Theories}},
{\em Nucl. Phys. B} {\bf 876} (2013) 556--574,
[\href{http://arxiv.org/abs/1307.0478}{{\tt arXiv:1307.0478}}].

\bibitem{Boughezal:2019xpp}
R.~Boughezal, C.-Y. Chen, F.~Petriello, and D.~Wiegand, {\it {Top quark decay
at next-to-leading order in the Standard Model Effective Field Theory}},
{\em Phys. Rev. D} {\bf 100} (2019), no.~5 056023,
[\href{http://arxiv.org/abs/1907.00997}{{\tt arXiv:1907.00997}}].

\bibitem{Agashe:2006at}
K.~Agashe, R.~Contino, L.~Da~Rold, and A.~Pomarol, {\it {A custodial symmetry
for $Zb\bar{b}$}}, {\em Phys. Lett. B} {\bf 641} (2006) 62--66,
[\href{http://arxiv.org/abs/hep-ph/0605341}{{\tt hep-ph/0605341}}].

\bibitem{Buchalla:1995vs}
G.~Buchalla, A.~J. Buras, and M.~E. Lautenbacher, {\it {Weak decays beyond
leading logarithms}}, {\em Rev. Mod. Phys.} {\bf 68} (1996) 1125--1244,
[\href{http://arxiv.org/abs/hep-ph/9512380}{{\tt hep-ph/9512380}}].

\bibitem{Chetyrkin:1996vx}
K.~G. Chetyrkin, M.~Misiak, and M.~M{\"u}nz, {\it {Weak radiative $B$-meson
decay beyond leading logarithms}}, {\em Phys. Lett. B} {\bf 400} (1997)
206--219, [\href{http://arxiv.org/abs/hep-ph/9612313}{{\tt hep-ph/9612313}}].
[Erratum: {\em Phys. Lett. B} {\bf 425}, 414 (1998)].

\bibitem{Aebischer:2015fzz}
J.~Aebischer, A.~Crivellin, M.~Fael, and C.~Greub, {\it {Matching of gauge
invariant dimension-six operators for $b\to s$ and $b\to c$ transitions}},
{\em JHEP} {\bf 05} (2016) 037, [\href{http://arxiv.org/abs/1512.02830}{{\tt
arXiv:1512.02830}}].

\bibitem{Grzadkowski:2008mf}
B.~Grzadkowski and M.~Misiak, {\it {Anomalous $Wtb$ coupling effects in the
weak radiative $B$-meson decay}}, {\em Phys. Rev. D} {\bf 78} (2008) 077501,
[\href{http://arxiv.org/abs/0802.1413}{{\tt arXiv:0802.1413}}]. [Erratum:
{\em Phys. Rev. D} {\bf 84}, 059903 (2011)].

\bibitem{Misiak:2608.29863}
M.~Misiak et~al., {\it {The inclusive $\bar B \to X_s \gamma$ decay rate with
higher precision}}, \href{http://arxiv.org/abs/2608.29863}{{\tt
arXiv:2608.29863}}.

\bibitem{Sikivie:1980hm}
P.~Sikivie, L.~Susskind, M.~B. Voloshin, and V.~I. Zakharov, {\it {Isospin
breaking in technicolor models}}, {\em Nucl. Phys. B} {\bf 173} (1980)
189--207.

\bibitem{Chivukula:1987py}
R.~S. Chivukula and H.~Georgi, {\it {Composite Technicolor Standard Model}}, 
{\em Phys. Lett. B} {\bf 188} (1987) 99--104.

\bibitem{DAmbrosio:2002ex}
G.~D'Ambrosio, G.~F. Giudice, G.~Isidori, and A.~Strumia, {\it {Minimal flavor
violation: An Effective field theory approach}}, {\em Nucl. Phys. B} {\bf
645} (2002) 155--187, [\href{http://arxiv.org/abs/hep-ph/0207036}{{\tt
hep-ph/0207036}}].

\bibitem{Jenkins:2013zja}
E.~E. Jenkins, A.~V. Manohar, and M.~Trott, {\it {Renormalization Group
Evolution of the Standard Model Dimension Six Operators I: Formalism and
$\lambda$ Dependence}}, {\em JHEP} {\bf 10} (2013) 087,
[\href{http://arxiv.org/abs/1308.2627}{{\tt arXiv:1308.2627}}].

\bibitem{Jenkins:2013wua}
E.~E. Jenkins, A.~V. Manohar, and M.~Trott, {\it {Renormalization Group
Evolution of the Standard Model Dimension Six Operators II: Yukawa
Dependence}}, {\em JHEP} {\bf 01} (2014) 035,
[\href{http://arxiv.org/abs/1310.4838}{{\tt arXiv:1310.4838}}].

\bibitem{Alonso:2013hga}
R.~Alonso, E.~E. Jenkins, A.~V. Manohar, and M.~Trott, {\it {Renormalization
Group Evolution of the Standard Model Dimension Six Operators III: Gauge
Coupling Dependence and Phenomenology}}, {\em JHEP} {\bf 04} (2014) 159,
[\href{http://arxiv.org/abs/1312.2014}{{\tt arXiv:1312.2014}}].

\bibitem{Allwicher:2023aql}
L.~Allwicher, G.~Isidori, J.~M. Lizana, N.~Selimovic, and B.~A. Stefanek, {\it
{Third-family quark-lepton Unification and electroweak precision tests}},
{\em JHEP} {\bf 05} (2023) 179, [\href{http://arxiv.org/abs/2302.11584}{{\tt
arXiv:2302.11584}}].

\bibitem{Stefanek:2024kds}
B.~A. Stefanek, {\it {Non-universal probes of composite Higgs models: new
bounds and prospects for FCC-ee}}, {\em JHEP} {\bf 09} (2024) 103,
[\href{http://arxiv.org/abs/2407.09593}{{\tt arXiv:2407.09593}}].

\bibitem{Haisch:2026eyq}
U.~Haisch and B.~A. Stefanek, {\it {Electroweak precision observables at NLL
order in the SMEFT}}, \href{http://arxiv.org/abs/2608.10064}{{\tt
arXiv:2608.10064}}.

\bibitem{Peskin:1990zt}
M.~E. Peskin and T.~Takeuchi, {\it {A New constraint on a strongly interacting
Higgs sector}}, {\em Phys. Rev. Lett.} {\bf 65} (1990) 964--967.

\bibitem{Peskin:1991sw}
M.~E. Peskin and T.~Takeuchi, {\it {Estimation of oblique electroweak
corrections}}, {\em Phys. Rev. D} {\bf 46} (1992) 381--409.

\bibitem{Buras:1998raa}
A.~J. Buras, {\it {Weak Hamiltonian, CP violation and rare decays}}, in {\em
{Les Houches Summer School in Theoretical Physics, Session 68: Probing the
Standard Model of Particle Interactions}}, pp.~281--539, 1998.
\newblock \href{http://arxiv.org/abs/hep-ph/9806471}{{\tt hep-ph/9806471}}.

\bibitem{Buchalla:1992zm}
G.~Buchalla and A.~J. Buras, {\it {QCD corrections to the $\bar s d Z$ vertex
for arbitrary top quark mass}}, {\em Nucl. Phys. B} {\bf 398} (1993) 285--300.

\bibitem{Buchalla:1993bv}
G.~Buchalla and A.~J. Buras, {\it {QCD corrections to rare $K$ and $B$ decays
for arbitrary top quark mass}}, {\em Nucl. Phys. B} {\bf 400} (1993) 225--239.

\bibitem{Misiak:1999yg}
M.~Misiak and J.~Urban, {\it {QCD corrections to FCNC decays mediated by $Z$
penguins and $W$ boxes}}, {\em Phys. Lett. B} {\bf 451} (1999) 161--169,
[\href{http://arxiv.org/abs/hep-ph/9901278}{{\tt hep-ph/9901278}}].

\bibitem{Buchalla:1998ba}
G.~Buchalla and A.~J. Buras, {\it {The rare decays $K \to \pi \nu \bar\nu$,
$B \to X \nu \bar\nu$ and $B \to l^+ l^-$: An Update}}, {\em Nucl. Phys. B}
{\bf 548} (1999) 309--327,
[\href{http://arxiv.org/abs/hep-ph/9901288}{{\tt hep-ph/9901288}}].

\bibitem{Bobeth:2013uxa}
C.~Bobeth, M.~Gorbahn, T.~Hermann, M.~Misiak, E.~Stamou, and M.~Steinhauser,
{\it {$B_{s,d} \to l^+ l^-$ in the Standard Model with Reduced Theoretical
Uncertainty}}, {\em Phys. Rev. Lett.} {\bf 112} (2014) 101801,
[\href{http://arxiv.org/abs/1311.0903}{{\tt arXiv:1311.0903}}].

\bibitem{Hermann:2013kca}
T.~Hermann, M.~Misiak, and M.~Steinhauser, {\it {Three-loop QCD corrections to
$B_s \to \mu^+ \mu^-$}}, {\em JHEP} {\bf 12} (2013) 097,
[\href{http://arxiv.org/abs/1311.1347}{{\tt arXiv:1311.1347}}].

\bibitem{Bobeth:2013tba}
C.~Bobeth, M.~Gorbahn, and E.~Stamou, {\it {Electroweak Corrections to
$B_{s,d} \to \ell^+ \ell^-$}}, {\em Phys. Rev. D} {\bf 89} (2014), no.~3
034023, [\href{http://arxiv.org/abs/1311.1348}{{\tt arXiv:1311.1348}}].

\bibitem{ATLAS:2018cur}
{\bf ATLAS} Collaboration, M.~Aaboud et~al., {\it {Study of the rare decays of
$B^0_s$ and $B^0$ mesons into muon pairs using data collected during 2015 and
2016 with the ATLAS detector}}, {\em JHEP} {\bf 04} (2019) 098,
[\href{http://arxiv.org/abs/1812.03017}{{\tt arXiv:1812.03017}}].

\bibitem{LHCb:2021awg}
{\bf LHCb} Collaboration, R.~Aaij et~al., {\it {Measurement of the $B^0_s \to
\mu^+\mu^-$ decay properties and search for the $B^0 \to \mu^+\mu^-$ and
$B^0_s \to \mu^+\mu^-\gamma$ decays}}, {\em Phys. Rev. D} {\bf 105} (2022),
no.~1 012010, [\href{http://arxiv.org/abs/2108.09283}{{\tt
arXiv:2108.09283}}].

\bibitem{LHCb:2021vsc}
{\bf LHCb} Collaboration, R.~Aaij et~al., {\it {Analysis of neutral $B$-meson
decays into two muons}}, {\em Phys. Rev. Lett.} {\bf 128} (2022), no.~4
041801, [\href{http://arxiv.org/abs/2108.09284}{{\tt arXiv:2108.09284}}].

\bibitem{CMS:2022mgd}
{\bf CMS} Collaboration, A.~Tumasyan et~al., {\it {Measurement of the $B^0_s
\to \mu^+\mu^-$ decay properties and search for the $B^0 \to \mu^+\mu^-$
decay in proton-proton collisions at $\sqrt{s}$~=~13~TeV}}, {\em Phys. Lett.
B} {\bf 842} (2023) 137955, [\href{http://arxiv.org/abs/2212.10311}{{\tt
arXiv:2212.10311}}].

\bibitem{Czaja:2024xxx}
M.~Czaja and M.~Misiak, {\it {Current Status of the Standard Model Prediction
for the $B_s \to \mu^+\mu^-$ Branching Ratio}}, {\em Symmetry} {\bf 16}
(2024), no.~7 917, [\href{http://arxiv.org/abs/2407.03810}{{\tt
arXiv:2407.03810}}].

\bibitem{Haisch:2024wnw}
U.~Haisch and L.~Schnell, {\it {Precision tests of third-generation four-quark
operators: one- and two-loop matching}}, {\em JHEP} {\bf 02} (2025) 038,
[\href{http://arxiv.org/abs/2410.13304}{{\tt arXiv:2410.13304}}].

\bibitem{Zhang:2014rja}
C.~Zhang, {\it {Effective field theory approach to top-quark decay at
next-to-leading order in QCD}}, {\em Phys. Rev. D} {\bf 90} (2014), no.~1
014008, [\href{http://arxiv.org/abs/1404.1264}{{\tt arXiv:1404.1264}}].

\bibitem{Gao:2012ja}
J.~Gao, C.~S. Li, and H.~X. Zhu, {\it {Top Quark Decay at Next-to-Next-to
Leading Order in QCD}}, {\em Phys. Rev. Lett.} {\bf 110} (2013), no.~4
042001, [\href{http://arxiv.org/abs/1210.2808}{{\tt arXiv:1210.2808}}].

\bibitem{Brucherseifer:2013iv}
M.~Brucherseifer, F.~Caola, and K.~Melnikov, {\it {${\cal O}(\alpha_s^2)$
corrections to fully-differential top quark decays}}, {\em JHEP} {\bf 04}
(2013) 059, [\href{http://arxiv.org/abs/1301.7133}{{\tt arXiv:1301.7133}}].

\bibitem{Buras:2005gr}
A.~J. Buras, M.~Gorbahn, U.~Haisch, and U.~Nierste, {\it {The rare decay $K^+
\to \pi^+ \nu \bar\nu$ at the next-to-next-to-leading order in QCD}}, {\em
Phys. Rev. Lett.} {\bf 95} (2005) 261805,
[\href{http://arxiv.org/abs/hep-ph/0508165}{{\tt hep-ph/0508165}}].

\bibitem{Buras:2006gb}
A.~J. Buras, M.~Gorbahn, U.~Haisch, and U.~Nierste, {\it {Charm Quark
Contribution to $K^+ \to \pi^+ \nu \bar \nu$ at Next-to-Next-to-Leading
Order}}, {\em JHEP} {\bf 11} (2006) 002,
[\href{http://arxiv.org/abs/hep-ph/0603079}{{\tt hep-ph/0603079}}]. [Erratum:
{\em JHEP} {\bf 11}, 167 (2012)].

\bibitem{Aguilar-Saavedra:2018ksv}
D.~Barducci et~al., {\it {Interpreting top-quark LHC measurements in the
standard-model effective field theory}},
\href{http://arxiv.org/abs/1802.07237}{{\tt arXiv:1802.07237}}.

\bibitem{BessidskaiaBylund:2016jvp}
O.~Bessidskaia~Bylund, F.~Maltoni, I.~Tsinikos, E.~Vryonidou, and C.~Zhang,
{\it {Probing top quark neutral couplings in the Standard Model Effective
Field Theory at NLO in QCD}}, {\em JHEP} {\bf 05} (2016) 052,
[\href{http://arxiv.org/abs/1601.08193}{{\tt arXiv:1601.08193}}].

\bibitem{deBeurs:2018pvs}
M.~de~Beurs, E.~Laenen, M.~Vreeswijk, and E.~Vryonidou, {\it {Effective
operators in $t$-channel single top production and decay}}, {\em Eur. Phys.
J. C} {\bf 78} (2018), no.~11 919,
[\href{http://arxiv.org/abs/1807.03576}{{\tt arXiv:1807.03576}}].

\bibitem{Rontsch:2014cca}
R.~R{\"o}ntsch and M.~Schulze, {\it {Constraining Couplings of Top Quarks to
the Z Boson in $ t \bar t + Z$ Production at the LHC}}, {\em JHEP}
{\bf 07} (2014) 091, [\href{http://arxiv.org/abs/1404.1005}{{\tt
arXiv:1404.1005}}]. [Erratum: {\em JHEP} {\bf 09}, 132 (2015)].

\bibitem{Rontsch:2015una}
R.~R{\"o}ntsch and M.~Schulze, {\it {Probing top-$Z$ dipole moments at the LHC
and ILC}}, {\em JHEP} {\bf 08} (2015) 044,
[\href{http://arxiv.org/abs/1501.05939}{{\tt arXiv:1501.05939}}].

\bibitem{Zhang:2016omx}
C.~Zhang, {\it {Single Top Production at Next-to-Leading Order in the Standard Model
Effective Field Theory}}, {\em Phys. Rev. Lett.} {\bf 116} (2016) 162002,
[\href{http://arxiv.org/abs/1601.06163}{{\tt arXiv:1601.06163}}].

\bibitem{Czarnecki:2010gb}
A.~Czarnecki, J.~G. K{\"o}rner, and J.~H. Piclum, {\it {Helicity fractions of W
bosons from top quark decays at NNLO in QCD}}, {\em Phys. Rev. D} {\bf 81}
(2010) 111503, [\href{http://arxiv.org/abs/1005.2625}{{\tt
arXiv:1005.2625}}].

\bibitem{ATLAS-CMS:2005.03799}
{\bf ATLAS, CMS} Collaboration, G.~Aad et~al., {\it {Combination of the W boson
polarization measurements in top quark decays using ATLAS and CMS data at
$\sqrt{s}$~=~8~TeV}}, {\em JHEP} {\bf 08} (2020) 051,
[\href{http://arxiv.org/abs/2005.03799}{{\tt arXiv:2005.03799}}].

\bibitem{ATLAS:2209.14903}
{\bf ATLAS} Collaboration, G.~Aad et~al., {\it {Measurement of the polarisation
of W bosons produced in top-quark decays using dilepton events at
$\sqrt{s}$~=~13~TeV with the ATLAS experiment}}, {\em Phys. Lett. B} {\bf
843} (2023) 137829, [\href{http://arxiv.org/abs/2209.14903}{{\tt
arXiv:2209.14903}}].

\bibitem{Reina:2511.16534}
L.~Reina and L.~Silvestrini, {\it {Electroweak precision tests}}, in {\em
{Encyclopedia of Particle Physics}} (C.~S. Fischer, F.-K. Guo, and A.~Pich,
eds.), vol.~2, pp.~405--427.
\newblock Elsevier, 2026.
\newblock \href{http://arxiv.org/abs/2511.16534}{{\tt arXiv:2511.16534}}.

\bibitem{Voutsinas:1908.01704}
G.~Voutsinas, E.~Perez, M.~Dam, and P.~Janot, {\it {Beam-beam effects on the
luminosity measurement at LEP and the number of light neutrino species}},
{\em Phys. Lett. B} {\bf 800} (2020) 135068,
[\href{http://arxiv.org/abs/1908.01704}{{\tt arXiv:1908.01704}}].

\bibitem{Janot:1912.02067}
P.~Janot and S.~Jadach, {\it {Improved Bhabha cross section at LEP and the
number of light neutrino species}}, {\em Phys. Lett. B} {\bf 803} (2020)
135319, [\href{http://arxiv.org/abs/1912.02067}{{\tt arXiv:1912.02067}}].

\bibitem{Brod:2105.02868}
J.~Brod, M.~Gorbahn, and E.~Stamou, {\it {Updated Standard Model Prediction for
$K \to \pi \nu \bar\nu$ and $\epsilon_K$}}, {\em PoS} {\bf BEAUTY2020}
(2021) 056, [\href{http://arxiv.org/abs/2105.02868}{{\tt arXiv:2105.02868}}].

\bibitem{NA62:2607.16413}
{\bf NA62} Collaboration, S.~Alibocus et~al., {\it {Measurement of the
branching ratio of the $K^+ \to \pi^+ \nu \bar\nu$ decay}}, {\em JHEP} {\bf
11} (2026) 143, [\href{http://arxiv.org/abs/2607.16413}{{\tt
arXiv:2607.16413}}].

\bibitem{Kulesza:2001.03031}
A.~Kulesza, L.~Motyka, D.~Schwartl{\"a}nder, T.~Stebel, and V.~Theeuwes, {\it
{Associated top quark pair production with a heavy boson: differential cross
sections at NLO+NNLL accuracy}}, {\em Eur. Phys. J. C} {\bf 80} (2020) 428,
[\href{http://arxiv.org/abs/2001.03031}{{\tt arXiv:2001.03031}}].

\bibitem{CMS:2019too}
{\bf CMS} Collaboration, A.~M. Sirunyan et~al., {\it {Measurement of top quark
pair production in association with a $Z$ boson in proton-proton collisions
at $\sqrt{s}$~=~13~TeV}}, {\em JHEP} {\bf 03} (2020) 056,
[\href{http://arxiv.org/abs/1907.11270}{{\tt arXiv:1907.11270}}].

\bibitem{ATLAS:2312.04450}
{\bf ATLAS} Collaboration, G.~Aad et~al., {\it {Inclusive and differential
cross-section measurements of $t\bar{t}Z$ production in $pp$ collisions at
$\sqrt{s}$~=~13~TeV with the ATLAS detector, including EFT and
spin-correlation interpretations}}, {\em JHEP} {\bf 07} (2024) 163,
[\href{http://arxiv.org/abs/2312.04450}{{\tt arXiv:2312.04450}}].

\bibitem{Buonocore:2306.16311}
L.~Buonocore, S.~Devoto, M.~Grazzini, S.~Kallweit, J.~Mazzitelli, L.~Rottoli,
and C.~Savoini, {\it {Precise Predictions for the Associated Production of a
$W$ Boson with a Top-Antitop Quark Pair at the LHC}}, {\em Phys. Rev. Lett.}
{\bf 131} (2023) 231901, [\href{http://arxiv.org/abs/2306.16311}{{\tt
arXiv:2306.16311}}].

\bibitem{CMS:2208.06485}
{\bf CMS} Collaboration, A.~Tumasyan et~al., {\it {Measurement of the cross
section of top quark-antiquark pair production in association with a $W$
boson in proton-proton collisions at $\sqrt{s}$~=~13~TeV}}, {\em JHEP} {\bf
07} (2023) 219, [\href{http://arxiv.org/abs/2208.06485}{{\tt
arXiv:2208.06485}}].

\bibitem{ATLAS:2401.05299}
{\bf ATLAS} Collaboration, G.~Aad et~al., {\it {Measurement of the total and
differential cross-sections of $t\bar{t}W$ production in $pp$ collisions at
$\sqrt{s}$~=~13~TeV with the ATLAS detector}}, {\em JHEP} {\bf 05} (2024)
131, [\href{http://arxiv.org/abs/2401.05299}{{\tt arXiv:2401.05299}}].

\bibitem{ATLAS:2403.09452}
{\bf ATLAS} Collaboration, G.~Aad et~al., {\it {Measurements of inclusive and
differential cross-sections of $t\bar{t}\gamma$ production in $pp$ collisions
at $\sqrt{s}$~=~13~TeV with the ATLAS detector}}, {\em JHEP} {\bf 10} (2024)
191, [\href{http://arxiv.org/abs/2403.09452}{{\tt arXiv:2403.09452}}].

\bibitem{Campbell:2020fhf}
J.~Campbell, T.~Neumann, and Z.~Sullivan, {\it {Single-top-quark production in
the $t$-channel at NNLO}}, {\em JHEP} {\bf 02} (2021) 040,
[\href{http://arxiv.org/abs/2012.01574}{{\tt arXiv:2012.01574}}].

\bibitem{ATLAS:2403.02126}
{\bf ATLAS} Collaboration, G.~Aad et~al., {\it {Measurement of $t$-channel
production of single top quarks and antiquarks in $pp$ collisions at 13 TeV
using the full ATLAS Run 2 data sample}}, {\em JHEP} {\bf 05} (2024) 305,
[\href{http://arxiv.org/abs/2403.02126}{{\tt arXiv:2403.02126}}]. [Erratum:
{\em JHEP} {\bf 06}, 024 (2025)].

\bibitem{CMS:2018lgn}
{\bf CMS} Collaboration, A.~M. Sirunyan et~al., {\it {Measurement of the single
top quark and antiquark production cross sections in the $t$ channel and
their ratio in proton-proton collisions at $\sqrt{s}$~=~13~TeV}}, {\em
Phys. Lett. B} {\bf 800} (2020) 135042,
[\href{http://arxiv.org/abs/1812.10514}{{\tt arXiv:1812.10514}}].

\bibitem{Kidonakis:2102.11300}
N.~Kidonakis and N.~Yamanaka, {\it {Higher-order corrections for $tW$
production at high-energy hadron colliders}}, {\em JHEP} {\bf 05} (2021)
278, [\href{http://arxiv.org/abs/2102.11300}{{\tt arXiv:2102.11300}}].

\bibitem{CMS:2022ytw}
{\bf CMS} Collaboration, A.~Tumasyan et~al., {\it {Measurement of inclusive and
differential cross sections for single top quark production in association
with a $W$ boson in proton-proton collisions at $\sqrt{s}$~=~13~TeV}}, {\em
JHEP} {\bf 07} (2023) 046, [\href{http://arxiv.org/abs/2208.00924}{{\tt
arXiv:2208.00924}}].

\bibitem{ATLAS:2407.15594}
{\bf ATLAS} Collaboration, G.~Aad et~al., {\it {Measurement of single top-quark
production in association with a $W$ boson in $pp$ collisions at
$\sqrt{s}$~=~13~TeV with the ATLAS detector}}, {\em Phys. Rev. D} {\bf 110}
(2024) 072010, [\href{http://arxiv.org/abs/2407.15594}{{\tt
arXiv:2407.15594}}].

\bibitem{Contino:2010rs}
R.~Contino, {\it {The Higgs as a Composite Nambu-Goldstone Boson}}, in {\em
{Theoretical Advanced Study Institute in Elementary Particle Physics: Physics
of the Large and the Small}}, pp.~235--306, 2011.
\newblock \href{http://arxiv.org/abs/1005.4269}{{\tt arXiv:1005.4269}}.

\bibitem{Agashe:2003zs}
K.~Agashe, A.~Delgado, M.~J. May, and R.~Sundrum, {\it {RS1, custodial isospin
and precision tests}}, {\em JHEP} {\bf 08} (2003) 050,
[\href{http://arxiv.org/abs/hep-ph/0308036}{{\tt hep-ph/0308036}}].

\bibitem{DiNoi:2025uhu}
S.~Di~Noi, H.~El~Faham, R.~Gr{\"o}ber, M.~Vitti, and E.~Vryonidou, {\it
{Constraining four-heavy-quark operators with top-quark, Higgs, and
electroweak precision data}}, {\em JHEP} {\bf 01} (2026) 025,
[\href{http://arxiv.org/abs/2507.01137}{{\tt arXiv:2507.01137}}].

\bibitem{Schwienhorst:2022yqu}
R.~Schwienhorst, D.~Wackeroth, et~al., {\it {Report of the Topical Group on Top
quark physics and heavy flavor production for Snowmass 2021}},
\href{http://arxiv.org/abs/2209.11267}{{\tt arXiv:2209.11267}}.

\bibitem{FCC:2018evy}
{\bf FCC} Collaboration, A.~Abada et~al., {\it {FCC-ee: The Lepton Collider:
Future Circular Collider Conceptual Design Report Volume 2}}, {\em Eur. Phys.
J. ST} {\bf 228} (2019), no.~2 261--623.

\bibitem{FCC:2025lpp}
{\bf FCC} Collaboration, M.~Benedikt et~al., {\it {Future Circular Collider
Feasibility Study Report: Volume 1, Physics, Experiments, Detectors}}, {\em
Eur. Phys. J. C} {\bf 85} (2025), no.~12 1468,
[\href{http://arxiv.org/abs/2505.00272}{{\tt arXiv:2505.00272}}]. [Erratum:
{\em Eur. Phys. J. C} {\bf 86}, 844 (2026)].

\bibitem{Defranchis:2025auz}
M.~M. Defranchis, J.~de~Blas, A.~Mehta, M.~Selvaggi, and M.~Vos, {\it {A
detailed study on the prospects for a $t \bar t$ threshold scan in $e^+e^-$
collisions}}, {\em JHEP} {\bf 11} (2025) 020,
[\href{http://arxiv.org/abs/2503.18713}{{\tt arXiv:2503.18713}}].

\bibitem{Greljo:2025ggc}
A.~Greljo, B.~A. Stefanek, and A.~Valenti, {\it {Cornering natural SUSY at a
Tera-$Z$ factory}}, {\em Phys. Lett. B} {\bf 871} (2025) 140009,
[\href{http://arxiv.org/abs/2507.03073}{{\tt arXiv:2507.03073}}].

\bibitem{Azzi:2019yne}
P.~Azzi et~al., {\it {Report from Working Group 1: Standard Model Physics at the
HL-LHC and HE-LHC}}, {\em CERN Yellow Rep. Monogr.} {\bf 7} (2019) 1--220,
[\href{http://arxiv.org/abs/1902.04070}{{\tt arXiv:1902.04070}}].

\bibitem{CMS:2026alc}
{\bf CMS} Collaboration, {\it {Measurement of the
inclusive cross section of top quark-antiquark pair production in association
with a $W$ boson in proton-proton collisions at $\sqrt{s}$~=~13.6~TeV}},
\href{https://cds.cern.ch/record/2972771}{CMS-PAS-TOP-25-014}, CERN, Geneva, 2026.

\bibitem{Kidonakis:2023jpj}
N.~Kidonakis and C.~Foster, {\it {Soft-gluon corrections in $t{\bar t}W$
production}}, {\em Phys. Lett. B} {\bf 854} (2024) 138708,
[\href{http://arxiv.org/abs/2312.00861}{{\tt arXiv:2312.00861}}].

\bibitem{Dobrescu:TOP2026}
B.~A. Dobrescu, ``{Nonstandard top decay and production}.'' Talk at the 19th
International Workshop on Top Quark Physics (TOP2026), Belek, Antalya,
T{\"u}rkiye, 7 October 2026,
\newblock \url{https://indico.cern.ch/event/1643686/contributions/7208162/}.

\end{thebibliography}


\providecommand{\href}[2]{#2}\begingroup\raggedright\endgroup

\end{document}